\documentclass[conference]{IEEEtran}
\IEEEoverridecommandlockouts
\usepackage{tabularx}
\usepackage{multirow}
\usepackage{array}
\usepackage{cite}
\usepackage{amsmath,amssymb,amsfonts,bm}
\usepackage{graphicx}
\usepackage{textcomp}
\usepackage{xcolor}
\usepackage{amsmath}
\usepackage{acronym}
\usepackage{hyperref}
\usepackage{bbm}
\usepackage{graphicx}
\usepackage{subcaption}
\usepackage{booktabs}
\usepackage{algorithm}
\usepackage{algpseudocode}
\usepackage[inline]{enumitem}

\def\BibTeX{{\rm B\kern-.05em{\sc i\kern-.025em b}\kern-.08em
    T\kern-.1667em\lower.7ex\hbox{E}\kern-.125emX}}

\newcommand{\algoname}{Algorithm}
\newcommand{\sectionname}{Sect.}

\newcommand{\figuresname}{Figs.}
\renewcommand{\tablename}{Table}

\newcommand{\theoremname}{Theorem}
\newcommand{\theoremsname}{Theorems}
\newcommand{\assumptionname}{Assumption}
\newcommand{\assumptionsname}{Assumptions}
\newtheorem{assumption}{Assumption}
\newtheorem{theorem}{Theorem}
\newcommand{\meter}{\,\mathrm{m}}
\newcommand{\Watt}{\,\mathrm{W}}
\newcommand{\mW}{\,\mathrm{mW}}
\newcommand{\dB}{\,\mathrm{dB}}
\newcommand{\MHz}{\,\mathrm{MHz}}
\newcommand{\GHz}{\,\mathrm{GHz}}

\newcommand{\Htran}{\mathsf{H}}
\newcommand{\Ttran}{\mathsf{T}}  
\newcommand{\dBm}{\,\mathrm{dBm}}

\newcommand{\Mbps}{\,\mathrm{Mbps}}
\newcommand{\Gbps}{\,\mathrm{Gbps}}

\usepackage{tikz}
\usetikzlibrary{arrows.meta, positioning}
\acrodef{2D}{bidimensional}
\acrodef{AWGN}{additive white Gaussian noise}
\acrodef{AdamW}{adaptive moment estimation with weight decay}
\acrodef{B5G}{beyond-5G}
\acrodef{CSA}{central satellite}
\acrodef{CFmMIMO}{cell-free massive \acs{MIMO}}
\acrodef{mMIMO}{massive \acs{MIMO}}
\acrodef{DPD} {disk Poisson Process} 
\acrodef{DRA}{direct radiating antenna}
\acrodef{DC}{direct current}
\acrodef{DoD}{depth of discharge}
\acrodef{eMBB}{enhanced mobile broadband}
\acrodef{E-GPW}{extended gridded population of world database}
\acrodef{FDM}{frequency division multiplexing}
\acrodef{FIR}{finite impulse response}
\acrodef{TFoA}{thinned \acs{FoA}}
\acrodef{FoA}{formation of arrays}
\acrodef{GEO}{geostationary Earth orbit}
\acrodef{GSO}{geosynchronous Earth orbit}
\acrodef{H-RRM}{heuristic radio resource management}
\acrodef{KPI}{key performance indicator}
\acrodef{IF}{intermediate frequency}
\acrodef{LEO}{low Earth orbit}
\acrodef{LoS}{line-of-sight}
\acrodef{MAI}{multiple access interference}
\acrodef{MB}{multi beam}
\acrodef{MEO}{medium Earth orbit}
\acrodef{MLP}{multi-layer perceptron}
\acrodef{mMTC}{massive machine-type communications}
\acrodef{eMTC}{enhanced machine-type communications}
\acrodef{PDD}{Poisson disk distribution}
\acrodef{EIRP}{effective isotropic radiated power}
\acrodef{NTN}{non terrestrial network}
\acrodef{URLLC}{ultra-reliable low-latency communications}
\acrodef{ECEF}{Earth-centered Earth-fixed}
\acrodef{GPS}{global positioning system}
\acrodef{HTFS}{high throughput fractionated satellite}
\acrodef{UHF}{ultra-high frequency}
\acrodef{FF}{formation flying}
\acrodef{MIMO}{multiple input multiple output}
\acrodef{M-MIMO}{massive multiple input multiple output}
\acrodef{GNC}{guidance navigation and control}
\acrodef{GNSS}{global navigation satellite system}
\acrodef{OFDM}{orthogonal frequency division multiplexing}
\acrodef{PHY}{physical-layer}
\acrodef{SA}{sub-array}
\acrodef{SADM}{solar array drive mechanism}
\acrodef{SG}{solar generator}
\acrodef{SNR}{signal-to-noise ratio}
\acrodef{SIR}{signal-to-interference ratio}
\acrodef{SINR}{signal-to-interference-plus-noise ratio}
\acrodef{SSPA}{solid-state power amplifier}
\acrodef{RF}{radio frequency}
\acrodef{R-GEO}{regional \acs{GEO}}
\acrodef{UT}{user terminal}
\acrodef{UE}{user equipment}
\acrodef{QVD}{quantized virtual distancing}
\acrodef{TDM}{time division multiplexing}
\acrodef{R-GEO}{regional GEO}
\acrodef{RRM}{radio resource management}
\acrodef{SSPA}{solid-state power amplifier}
\acrodef{BLER}{block error rate}
\acrodef{DL}{downlink}
\acrodef{UL}{uplink}
\acrodef{PSD}{power spectral density}
\acrodef{UDSM}{ultra deep sub-micron}
\acrodef{PEPS}{power energy platform simulation}
\acrodef{SE}{spectral efficiency}
\acrodef{wrt}{with respect to}
\acrodef{OBP}{on-board digital processor}
\acrodef{UDSM}{ultra-deep-sub-micron}

\acrodef{3GPP}{third generation partnership project}
\acrodef{AWGN}{additive white Gaussian noise}
\acrodef{B5G}{beyond-5G}
\acrodef{CS}{central satellite}
\acrodef{DRA}{direct radiating antenna}
\acrodef{DC}{direct current}
\acrodef{DoD}{depth of discharge}
\acrodef{eMBB}{enhanced mobile broadband}
\acrodef{FDM}{frequency division multiplexing}
\acrodef{FIR}{finite impulse response}
\acrodef{TFoA}{thinned \acs{FoA}}
\acrodef{FoA}{formation of arrays}
\acrodef{GEO}{geostationary Earth orbit}
\acrodef{GSO}{geosynchronous Earth orbit}
\acrodef{KPI}{key performance indicator}
\acrodef{IF}{intermediate frequency}
\acrodef{LEO}{low Earth orbit}
\acrodef{LoS}{line-of-sight}
\acrodef{MAI}{multiple access interference}
\acrodef{MEO}{medium Earth orbit}
\acrodef{mMTC}{massive machine-type communications}
\acrodef{eMTC}{enhanced machine-type communications}
\acrodef{EIRP}{effective isotropic radiated power}
\acrodef{NTN}{non terrestrial network}
\acrodef{URLLC}{ultra-reliable low-latency communications}
\acrodef{ECEF}{Earth-centered Earth-fixed}
\acrodef{GPS}{global positioning system}
\acrodef{HTFS}{high throughput fractionated satellite}
\acrodef{HTS}{high throughput satellite}
\acrodef{UHF}{ultra-high frequency}
\acrodef{FF}{formation flying}
\acrodef{MIMO}{multiple input multiple output}
\acrodef{GNC}{guidance navigation and control}
\acrodef{NTN}{non-terrestrial network}
\acrodef{GNSS}{global navigation satellite system}
\acrodef{OFDM}{orthogonal frequency division multiplexing}
\acrodef{PHY}{physical-layer}
\acrodef{SA}{satellite array}
\acrodef{SADM}{solar array drive mechanism}
\acrodef{SG}{solar generator}
\acrodef{SNR}{signal-to-noise ratio}
\acrodef{SIR}{signal-to-interference ratio}
\acrodef{SINR}{signal-to-interference-plus-noise ratio}
\acrodef{SSPA}{solid-state power amplifier}
\acrodef{RF}{radio frequency}
\acrodef{R-GEO}{regional \acs{GEO}}
\acrodef{UT}{user terminal}
\acrodef{UE}{user equipment}
\acrodef{TDM}{time division multiplexing}
\acrodef{RRM}{radio resource management}
\acrodef{SSPA}{solid-state power amplifier}
\acrodef{BLER}{block error rate}
\acrodef{DL}{downlink}
\acrodef{UL}{uplink}
\acrodef{RV}{random variable}
\acrodef{PSD}{power spectral density}
\acrodef{UDSM}{ultra deep sub-micron}
\acrodef{PEPS}{power energy platform simulation}
\acrodef{SE}{spectral efficiency}
\acrodef{wrt}{with respect to}
\acrodef{OBP}{on-board digital processor}
\acrodef{UDSM}{ultra-deep-sub-micron}
\acrodef{UC}{user-centric}
\acrodef{CSI}{channel state information}
\acrodef{PAC}{per-antenna constraint}
\acrodef{FPAC}{fair \acs{PAC}}
\acrodef{MPC}{maximum power constraint}
\acrodef{AWGN}{additive white Gaussian noise}
\acrodef{TX}{transmit}
\acrodef{MMSE}{minimum mean square error}
\acrodef{MF}{matched filter}
\acrodef{ZF}{zero forcing}
\acrodef{ELSA}{enhanced logarithmic spiral array}
\acrodef{UPA}{uniform planar array}
\acrodef{NB}{narrowband}
\acrodef{WB}{wideband}
\acrodef{BFN}{beamforming network}
\acrodef{MD-MIQP}{minimum distance mixed integer quadratic problem}
\acrodef{PDF}{probability density function}
\acrodef{NPR}{noise-to-power ratio}
\acrodef{HPA}{high power amplifier}
\acrodef{CF}{cell-free}
\acrodef{3GPP}{third generation partnership project}
\acrodef{UC-MIMO}{user centric MIMO}
\acrodef{VHTS}{very high throughput satellites}
\acrodef{PM-MIMO}{pragmatic M-MIMO}
\acrodef{NR}{new radio}
\acrodef{LMS}{land mobile satellite}
\acrodef{IM}{intermodulation}
\acrodef{OBO}{output back-off}
\acrodef{FDD}{frequency division duplexing}
\acrodef{TDD}{time division duplexing}
\acrodef{BLER}{block error rate}
\acrodef{rv}{random variable}
\acrodef{COB}{center of beam}
\acrodef{ISL}{inter-satellite link}
\acrodef{AP}{access point}
\acrodef{SVD}{single value decomposition}
\acrodef{CW}{continuous wave}
\acrodef{AOCS}{attitude and orbit control system}
\acrodef{LSTM}{long short-term memory}
\acrodef{CPU}{central processing unit}
\acrodef{GPU}{graphics processing unit}
\acrodef{TPU}{tensor processing unit}
\acrodef{MMF}{max-min fairness}
\acrodef{MHA}{multi-head attention}
\acrodef{FFN}{feed-forward network}
\acrodef{MSE}{mean square error}
\acrodef{CDF}{cumulative distribution function}
\acrodef{EPA}{equal power allocation}
\acrodef{FPA}{fractional power allocation}
\acrodef{TNN}{transformer neural network}
\acrodef{RT}{real-time}
\acrodef{ReLU}{rectified linear unit}
\acrodef{SLM}{small language model} 
\acrodef{TT}{Tree-Transformer} 
\acrodef{EE}{energy efficiency} 
\acrodef{LLM}{Large language model} 
\acrodef{DNN}{deep neural network}
\acrodef{QoS}{quality-of-service}
\acrodef{CPU}{central processing unit}
\acrodef{JSON}{javascript object notation}
\acrodef{CFE}{closed-form expression}
\acrodef{RB}{rule-based}
\acrodef{CR}{correction rate}
\acrodef{CI}{confidence interval}

\begin{document}

\bstctlcite{IEEEexample:BSTcontrol} 


\title{
A Small-Language-Model Controller for Multi- Constraint Power Allocation in Cell-Free mMIMO}


 \author{
\IEEEauthorblockN{Irched Chafaa,   Giacomo Bacci, \emph{Senior Member, IEEE}, Luca Sanguinetti, \emph{Fellow, IEEE}
\thanks{ 
 \newline \indent The authors are with the Dip. Ingegneria dell'Informazione, University of Pisa, Via Caruso 16, 56122, Pisa, Italy (e-mail: irched.chafaa@ing.unipi.it, \{giacomo.bacci, luca.sanguinetti\}@unipi.it). This work was supported by the Smart Networks and Services Joint Undertaking (SNS JU) under the European Union’s Horizon Europe research and innovation program under Grant Agreement No 101192369 (6G-MIRAI), and by the project FoReLab, funded by the Italian Ministry of Education and Research (MUR).
}
}}
\maketitle

\begin{abstract} 
This paper introduces a learning framework for joint uplink and downlink power allocation in cell-free massive MIMO networks under multiple  constraints, including power budgets, \acl{QoS}, fronthaul capacity, and \acl{EE}. While optimization-based methods are computationally demanding, conventional neural networks lack the adaptability and interpretability needed to handle multiple conflicting constraints. To overcome these limitations, we augment a scalable, linear-complexity \ac{TT} power prediction model with a \ac{SLM}-based adaptive controller. Through structured reasoning, this controller dynamically supervises and adjusts the \ac{TT} predicted powers  to satisfy multiple constraints via power redistribution and \acl{AP}-\acl{UE} association refinement without retraining the \ac{TT} model, while also generating human-readable explanations for its decisions. Additionally, we provide a theoretical analysis linking \ac{TT} power prediction error directly to spectral efficiency. Simulation results show that the integrated \ac{TT}-\ac{SLM} framework reduces constraint violations compared to a standalone \ac{TT} baseline and a deterministic rule-based controller while boosting spectral efficiency and reducing transmission power under heavy network loads. 
\end{abstract}

\medskip

\acresetall 
 \section{Introduction}\label{sec:intro}
The rise of data-intensive applications and the densification of wireless networks have placed unprecedented demands on radio resource management systems. \Ac{CFmMIMO} has emerged as a promising architecture for beyond-5G  networks, in which a large number of geographically distributed \acp{AP} jointly serve  \acp{UE} in the coverage area without cell boundaries \cite{ngo2017cell, demir2021foundations}, to achieve better coverage uniformity and \ac{SE} compared to conventional cellular networks. However, the joint operation of distributed \acp{AP} introduces new challenges in resource management: power allocation decisions must simultaneously satisfy a heterogeneous set of constraints including per-\ac{UE} and per-\ac{AP} power budgets, individual \ac{QoS} requirements, limited fronthaul capacity between \acp{AP} and the \ac{CPU}, and network-wide energy efficiency targets. These constraints are coupled across \acp{UE} and \acp{AP}, making the joint optimization problem non-convex, high-dimensional, and computationally complex.

\subsection{Related work}
Power control in \ac{CFmMIMO} has been widely studied using optimization-based methods, which provide convergence guarantees but scale poorly with the number of \acp{UE} and \acp{AP} \cite{farooq2020accelerated,demir2021foundations}. Closed-form solutions for the max-min \ac{SE} problem under power constraints were derived in \cite{miretti2022closed}, while extensions considering fronthaul and \ac{EE} constraints were investigated in \cite{bjornson2019making,papazafeiropoulos2021towards}. However, jointly handling these heterogeneous constraints remains challenging due to the resulting non-convexity and lack of tractable solutions.


Recent work has explored \acp{DNN} for near-optimal power allocation with low inference cost \cite{kim2023survey,kocharlakota2024pilot,chafaa2025transformer}. Despite promising performance, these methods are typically designed for fixed objectives and constraints, require retraining when network size changes, and offer limited interpretability. Moreover, constrained learning approaches such as Lagrangian-based training \cite{eisen2019learning}, deep unfolding \cite{hu2020iterative}, and meta-learning \cite{shen2019lorm} improve multiple-constraint handling or adaptability. However, none simultaneously achieves scalability across network sizes, adaptability to changing constraints, and interpretable outcome, which motivates the framework proposed in this work.

\acp{LLM} have recently attracted attention as general-purpose reasoning engines for complex decision-making tasks in wireless communications. By leveraging their  contextual understanding and  learning capabilities, they can process diverse multimodal input  to enable adaptive resource optimization such as traffic prediction, spectrum allocation, and proactive energy-saving strategies, outperforming traditional optimization algorithms in highly complex environments~\cite{navidan2025closed,lee2025ai, shao2024wirelessllm, maatouk2024large, noh2025adaptive, wei2026large, zhou2025large, mongaillard2024large, tong2025wirelessagent, lee2026llm}. However, existing work primarily treats \acp{LLM} as end-to-end solvers that directly produce resource allocation decisions from natural-language descriptions of the network state, which is problematic for several reasons: 
\begin{enumerate*}[label=(\emph{\roman*}),leftmargin=*]
\item \acp{LLM} are prone to arithmetic hallucinations when performing precise numerical optimization; 
\item their inference latency is prohibitive for real-time operation; and 
\item they cannot easily exploit the structure of the optimization problem. 
\end{enumerate*}
Our alternative approach is to use a \ac{SLM} ~\cite{van2025survey}, with a customized compact prompt, as a controller that operates on top of specialized \ac{DNN} predictor, combining the low-complexity inference of task-specific \ac{DNN} with the contextual reasoning and interpretability of language models. 
\acp{SLM} are compact, low-latency and parameter-efficient language models, as opposed to \acp{LLM} that require greater computation resources. This hybrid approach has not been explored yet for multi-constraint power allocation in \ac{CFmMIMO}.

\subsection{Contributions}


 Building on our \ac{TT} architecture proposed in \cite{chafaa2025tree}, which predicts \ac{UL} and \ac{DL} powers under power constraints only in \ac{CFmMIMO}  networks, we introduce a hybrid \ac{TT}-\ac{SLM} framework that augments the \ac{TT} predictor with an \ac{SLM}-based adaptive controller to handle heterogeneous constraints. The main contributions of this paper are as follows.
 
\begin{itemize}
\item \textbf{Multi-constraint formulation.} 
We extend the formulation of \cite{chafaa2025tree} to a joint \ac{UL} and \ac{DL} power allocation problem that explicitly incorporates \ac{QoS}, fronthaul capacity, and \ac{EE} constraints 
alongside power budgets, and motivate the need for a supervisory correction layer on top of the \ac{TT} predictor.

\item \textbf{\acs{SLM}-based controller.} 
We design a prompt-based \ac{SLM} controller that supervises 
the \ac{TT} output and applies corrections to reduce constraint violations without requiring retraining of the \ac{TT} model. The controller's design elements  are all new with respect to \cite{chafaa2025tree} and to the existing literature on learning-based resource allocation in \ac{CFmMIMO}. 
We demonstrate through comparison with a deterministic rule-based controller applying identical corrective operations that the \ac{SLM}'s contextual reasoning over the joint violation state provides measurable improvements in constraint satisfaction beyond what fixed correction parameters can achieve.


\item \textbf{Theoretical analysis.} Our previous work~\cite{chafaa2025tree} provides no theoretical analysis of the \ac{TT} architecture. By applying established results from statistical learning theory, we derive an upper bound on the power prediction error, leading to an upper bound on the per-\ac{UE} \ac{SE} degradation specific to our \ac{TT} architecture. This shows that accurate learning in the power  space translates into good \ac{SE} performance, providing a theoretical motivation for the proposed learning-based approach.




\item \textbf{Interpretability through natural language explanations.} The \ac{SLM} generates human-readable explanations of its correction decisions, describing the detected violations and the  correction strategy. This provides a level of interpretability that is not accessible in purely end-to-end \ac{DNN} or fixed rule-based controllers, enabling transparent and auditable resource allocation suitable for operator auditing, compliance, and automated dataset generation.


\item \textbf{Numerical evaluation.} Numerical results demonstrate that the \ac{TT}-\ac{SLM} framework reduces constraint violations compared to a standalone \ac{TT}. It reduces \ac{DL} transmit power by $77\%$ across all tested \ac{UE} loads, and increases \ac{SE} by $34\%$ under heavy network loads. We also show that a one-billion (1B) parameter model provides good correction performance with the lowest inference time, confirming the suitability of a compact \ac{SLM} controller for resource-constrained deployment.

\end{itemize}

The remainder of this paper is organized as follows. \sectionname~\ref{sec:system} describes the system model. \sectionname~\ref{sec:problem} formulates the joint multi-constraint \ac{UL} and \ac{DL} power allocation problem. \sectionname~\ref{sec:tt_architecture} reviews the \ac{TT} architecture proposed in our earlier work \cite{chafaa2025tree}. \sectionname~\ref{sec:analysis} provides the theoretical analysis for its performance. \sectionname~\ref{sec:controller} presents the proposed \ac{SLM} constraint-aware controller. Numerical results are discussed in \sectionname~\ref{sec:results}, and conclusions are drawn in \sectionname~\ref{sec:conclusion}.


\section{System model}
\label{sec:system}

\begin{figure}[t]
  \centering
 \includegraphics[width=0.8\columnwidth]{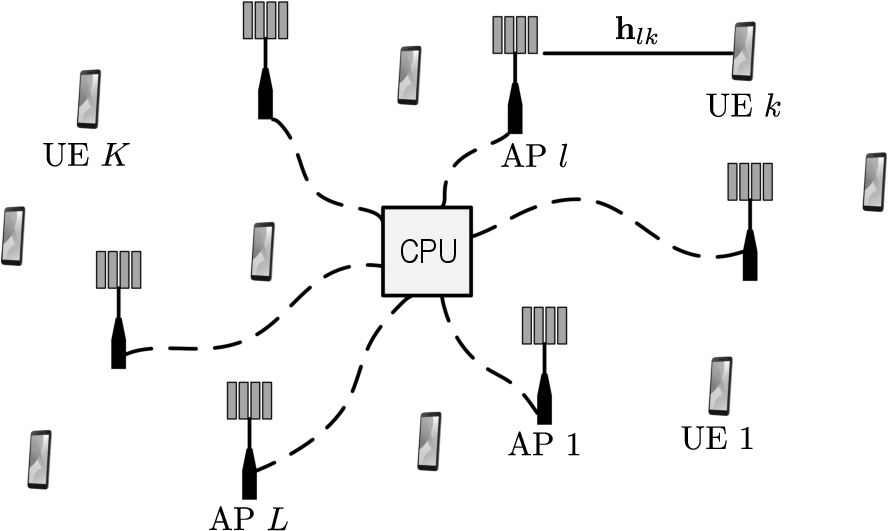}
  \caption{Cell-free \acs{mMIMO} network with $L$ \acsp{AP} serving $K$ \acsp{UE} without cell boundaries.}
  \label{fig:cfmMIMO}
  \vspace*{-0.5cm}
\end{figure}

We consider a \ac{CFmMIMO} network, illustrated in \figurename~\ref{fig:cfmMIMO}, with $K$ single-antenna \acp{UE} and $L$ \acp{AP}, each having $N$ antennas. Each \ac{AP} is connected to a \ac{CPU} via fronthaul links with limited capacity $C_l^{\mathrm{FH}}$. The network operates under a standard \ac{TDD} protocol \cite{demir2021foundations}, where  $\tau_c$ symbols of each coherence block are allocated to \ac{UL} training ($\tau_p$), \ac{UL} data ($\tau_u$), and \ac{DL} data ($\tau_d$), with $\tau_c \geq \tau_p + \tau_u + \tau_d$. We adopt a narrowband channel model and assume that channels remain constant over a coherence block. The channel vector $\mathbf{h}_{lk}$ between \ac{AP} $l$ and \ac{UE} $k$ is modeled as~\cite{demir2021foundations}:
\begin{align}\label{eq:channel_model}
  \mathbf{h}_{lk} = \sqrt{\beta_{lk}} \mathbf{R}_{lk}^{1/2} \mathbf{g}_{lk},
\end{align}
where $\beta_{lk}$ is the large-scale fading coefficient, accounting for path loss and shadowing, $\mathbf{R}_{lk} \in \mathbb{C}^{N \times N}$ is the spatial correlation matrix at \ac{AP} $l$ per \ac{UE} $k$, and $\mathbf{g}_{lk} \sim \mathcal{N}_C(\mathbf{0}, \mathbf{I}_N)$ is an i.i.d. complex Gaussian vector representing the small-scale fading, where $\mathbf{I}_N$ is the $N \times N$ identity matrix. We assume that the channels $\{\mathbf{h}_{lk}; l=1,\ldots,L\}$ are independent and call $\mathbf{h}_{k} = \left[\mathbf{h}_{1k}^\Ttran, \ldots, \mathbf{h}_{Lk}^\Ttran \right]^\Ttran \in \mathbb{C}^{LN}$ the collective channel from all \acp{AP} to \ac{UE} $k$.

The \ac{CPU} computes the estimate of $\mathbf{h}_{k}$ on the basis of received pilot sequences transmitted during the training phase \cite{demir2021foundations}. The \ac{MMSE} estimate is $\widehat{\mathbf{h}}_{k} = [\widehat{\mathbf{h}}_{1k}^\Ttran, \ldots, \widehat{\mathbf{h}}_{Lk}^\Ttran ]^\Ttran$ with \cite[\sectionname~IV]{demir2021foundations}
\begin{align}
\widehat{\mathbf{h}}_{lk} = \mathbf{R}_{lk} \mathbf{Q}_{lk}^{-1} \left( \sum_{i\in\mathcal{P}_k}\mathbf{h}_{li} +  \frac{1}{\sqrt{\tau_p \rho}} \mathbf{n}_{lk} \right) \sim \mathcal{N}_C \left( \mathbf{0}_N, \mathbf{\Phi}_{lk} \right),
\end{align}
where $\rho$ is the \ac{UL} pilot power of each \ac{UE}, $\mathbf{n}_{lk} \sim \mathcal{N}_C(\mathbf{0}_{N}, \sigma^2\mathbf{I}_{N})$ is the thermal noise, $\mathcal{P}_k$ is the set of pilot-sharing \acp{UE}, and $\mathbf{\Phi}_{lk} = \mathbf{R}_{lk} \mathbf{Q}_{lk}^{-1} \mathbf{R}_{lk}$, where $\mathbf{Q}_{lk}=\sum_{i\in\mathcal{P}_k}\mathbf{R}_{li}+\frac{\sigma^2}{\tau_p\rho}\mathbf{I}_N$. Hence, $\widehat{\mathbf{h}}_{k} \sim \mathcal{N}_C \left( \mathbf{0}_{LN}, \mathbf{\Phi}_{k} \right)$, with $\mathbf{\Phi}_{k} = {\mathrm{diag}}(\mathbf{\Phi}_{1k},\ldots,\mathbf{\Phi}_{Lk})$. Note that the method proposed in this paper can be applied to other channel estimation schemes.

\subsection{Uplink and downlink spectral efficiency}
An achievable \ac{UL} \ac{SE} of \ac{UE} $k$ is given by the use-and-then-forget bound \cite[\sectionname~V]{demir2021foundations}:
\begin{align}\label{eq:spectral_efficiency_uplink}
  \mathrm{\ac{SE}}_k^\mathrm{UL} = \frac{\tau_u}{\tau_c} \log_2\!\left(1 + \mathrm{SINR}_k^\mathrm{UL}\right),
\end{align}
with \ac{UE} $k$'s effective \ac{SINR} defined as
\begin{align}
\frac{p_k^\text{UL} \left| \mathbb{E}\!\left\{ \mathbf{v}_{k}^\Htran \mathbf{A}_k \mathbf{h}_{k} \right\} \right|^2}
{\sum\limits_{i=1}^K p_i^\text{UL} \mathbb{E}\!\left\{\! \left| \mathbf{v}_{k}^\Htran \mathbf{A}_k \mathbf{h}_{i} \right|^2 \!\right\}
\!-\! p_k^\text{UL} \left| \mathbb{E}\!\left\{\! \mathbf{v}_{k}^\Htran \mathbf{A}_k \mathbf{h}_{k} \!\right\} \right|^2
\!+\! \sigma^2 \mathbb{E}\!\left\{\! \| \mathbf{A}_k \mathbf{v}_k \|^2 \!\right\}}.
\end{align}
Here, $p_k^\mathrm{UL}$ is the \ac{UL} transmit power of user $k$; $\mathbf{v}_{k}\in\mathbb{C}^N$ is the combining vector; and $\mathbf{A}_k = {\mathrm{diag}}(\mathbf{A}_{k1},\ldots,\mathbf{A}_{kL})$  is a block-diagonal matrix with $\mathbf{A}_{kl}=\mathbf{I}_N$ if \ac{AP} $l$ serves \ac{UE} $k$, and $\mathrm{diag}(\mathbf{0}_N)$ otherwise. The expectation is taken with respect to all sources of randomness. Although the bound in \eqref{eq:spectral_efficiency_uplink} is valid for any combiner $\mathbf{v}_{k}$, we consider the \ac{MMSE} combiner, given by \cite[\sectionname~V]{demir2021foundations}: 
\begin{align}
\mathbf{v}_{k} = p_k^\mathrm{UL}\left( \sum_{{i}=1}^{K} p_i^\mathrm{UL} \mathbf{A}_k \left(\widehat{\mathbf{h}}_i \widehat{\mathbf{h}}_i^\Htran + \mathbf{C}_i \right) \mathbf{A}_k + \sigma^2 \mathbf{I}_{LN} \right)^{-1}\mathbf{A}_k \widehat{\mathbf{h}}_{k}, 
\end{align}
where $\mathbf{C}_i$ is the error correlation matrix of the collective channel $\mathbf{h}_{i}$ \cite[\sectionname~IV]{demir2021foundations}. 

Similarly, the \ac{DL} \ac{SE} of user $k$ is \cite[\sectionname~VI]{demir2021foundations}
\begin{align}\label{eq:spectral_efficiency_downlink}
  \mathrm{\ac{SE}}_k^\mathrm{DL} = \frac{\tau_d}{\tau_c}\log_2\!\left(1 + \mathrm{SINR}_k^\mathrm{DL}\right),
\end{align}
where \ac{UE} $k$'s effective \ac{SINR} is
\begin{align}
\frac{p_k^\text{DL} \left| \mathbb{E}\!\left\{ \mathbf{h}_{k}^\Htran \mathbf{A}_k \mathbf{w}_{k} \right\} \right|^2}{\sum\limits_{i=1}^K p_i^\text{DL} \mathbb{E}\!\left\{ \left| \mathbf{h}_{k}^\Htran \mathbf{A}_i \mathbf{w}_{i} \right|^2 \right\} - p_k^\text{DL} \left| \mathbb{E}\!\left\{ \mathbf{h}_{k}^\Htran \mathbf{A}_k \mathbf{w}_{k} \right\} \right|^2 + \sigma^2}.
\end{align}
Here, $p_{k}^\mathrm{DL}$ is the \ac{DL} power allocated to serve \ac{UE} $k$ such that $p_{k}^\mathrm{DL}=\sum_{l=1}^{L}{p_{k,l}^\mathrm{DL}}$, with $p_{k,l}^\mathrm{DL} \in \mathclose{[}0,\overline{P}_l^\mathrm{DL}\mathclose{]}$ being \ac{AP} $l$'s transmit power allocated for user $k$; $\overline{P}_l^\mathrm{DL}$ is the maximum power per \ac{AP}; and $\mathbf{w}_{k}\in \mathbb{C}^{LN}$ is the associated unit-norm precoding vector.  We use the \ac{MMSE} precoder $\mathbf{w}_{i} = \mathbf{v}_{i} / \|\mathbf{A}_{i}\mathbf{v}_{i}\|$ \cite{demir2021foundations}. Since the collective precoder vector $\mathbf{w}_k$ depends on $p_{k,l}^{\mathrm{DL}}$, the \ac{DL} \ac{SINR}  depends on the per-\ac{AP} power split.


\section{Problem formulation}
\label{sec:problem} 
Given the system described in \sectionname~\ref{sec:system}, the objective is to design power allocation policies for both \ac{UL} and \ac{DL} transmissions that optimize fairness across users in terms of \ac{SE}, while enforcing practical system constraints beyond power constraints. The constraints can be categorized into: 
\begin{enumerate*}[label=(\emph{\roman*})]
\item local constraints (power budgets);
\item probabilistic \ac{QoS} constraints; and 
\item global system-level constraints (fronthaul and \ac{EE}).
\end{enumerate*}
The max-min \ac{SE} objective and the \ac{EE} constraint introduce a tradeoff between user fairness and global power efficiency.

Formally, the optimization problem in \ac{UL} is formulated as a max-min \ac{SE} problem with additional constraints: 
\begin{align}
\label{opt_UL}
\max_{\{p_k^\mathrm{UL}\geq 0\}}
\quad & \min_k \ \textrm{SE}_k^\mathrm{UL} \\
\textrm{s.t.}\quad
&  p_k^{\mathrm{UL}} \le \overline{P}_k^{\mathrm{UL}} \quad \forall k \quad\quad\, \textrm{(power budget)} \label{eq:ul_power}\\
& {\color{blue}B} \ \mathrm{SE}_k^{\mathrm{UL}} \ge \gamma_k^{\mathrm{UL}} \quad \forall k \quad\,\,\, \textrm{(\ac{QoS})} \label{eq:ul_QoS}\\
 &   R_{l}^{\mathrm{UL}} \leq C_l^{\mathrm{FH}} \quad \forall l \quad\quad \textrm{(fronthaul capacity)} \label{eq:ul_fc}\\
 &  \frac{{\color{blue}B }\ \sum_{k=1}^K \mathrm{SE}_k^{\mathrm{UL}}}{P_{\mathrm{tot}}^{\mathrm{UL}}} \geq \eta_0^{\mathrm{UL}}  \,\,\,\, \textrm{(\ac{EE})}\label{eq:ul_EE}.
\end{align}
An analogous formulation for the \ac{DL} case yields
\begin{align}
\label{opt_DL}
\max_{\{p_{k,l}^\mathrm{DL}\geq 0\}}
\quad & \min_k \ \textcolor{blue}{\textrm{SE}_k^\mathrm{DL}} \\
\textrm{s.t.}\quad
&  \sum_{k=1}^{K} p_{k,l}^\mathrm{DL} \leq \overline{P}_l^\mathrm{DL} \quad \forall l \quad\,\, \textrm{(power budget)} \label{eq:dl_power}\\
& {\color{blue}B } \ \mathrm{SE}_k^{\mathrm{DL}} \ge \gamma_k^{\mathrm{DL}} \quad \forall k \quad\quad\,\, \textrm{(\ac{QoS})} \label{eq:dl_QoS}\\
 &   \sum_{k=1}^K R_{l,k}^{\mathrm{DL}} \leq C_l^{\mathrm{FH}} \quad \forall l \quad \textrm{(fronthaul capacity)} \label{eq:dl_fc}\\
 & \frac{{\color{blue}B } \ \sum_{k=1}^K \mathrm{SE}_k^{\mathrm{DL}}}{P_{\mathrm{tot}}^{\mathrm{DL}}} \geq \eta_0^{\mathrm{DL}}  \quad\,\,\, \textrm{(\ac{EE})}\label{eq:dl_EE}
\end{align}
where $\overline{P}_k^\mathrm{UL}$ is the maximum \ac{UL} power for user $k$; $\gamma_k^{\mathrm{UL}}$ (respectively, $\gamma_k^{\mathrm{DL}}$) is the smallest acceptable {\color{blue}rate} in \ac{UL} (respectively, \ac{DL}); $R_{l}^{\mathrm{UL}}=  \sum_{k=1}^K a_{l,k} {\color{blue}B } \mathrm{SE}_k^{\mathrm{UL}} $ represents the fronthaul cost of transporting received signals from \acp{AP} to the \ac{CPU} and is approximated as the aggregate user rates where $a_{l,k} \in \{0,1\}$ indicates whether the \ac{AP} serves the \ac{UE}; $R_{l,k}^{\mathrm{DL}}= \alpha a_{l,k} {\color{blue}B } \mathrm{SE}_k^{\mathrm{DL}} $ is the fronthaul rate required for \ac{AP} $l$ to serve user $k$ with $\alpha>1$ being a factor accounting for  overhead such as headers, coding and data duplication; $P_{\mathrm{tot}}^{\mathrm{UL}} = \mu^{\mathrm{UL}} + \sum_{k=1}^Kp_k^{\mathrm{UL}}$ with $\mu^{\mathrm{UL}}$ being the aggregate circuit power consumption \cite{bjornson2018energy}; and $\eta_0^{\mathrm{UL}}$ is the minimum required \ac{EE} (similarly, $P_{\mathrm{tot}}^{\mathrm{DL}} = \mu^{\mathrm{DL}} + \sum_{k=1}^Kp_k^{\mathrm{DL}}$). 


Solving the above optimization problems is intractable given that they are non-convex, high-dimensional, tightly coupled across \acp{UE} and \acp{AP}, and involve binary \ac{AP}-{UE} association variables. Moreover, there is no available optimal closed-form solution that provides the \ac{UL} and \ac{DL} powers with \ac{AP}-\ac{UE} association considering all the constraints simultaneously. There exist iterative solvers that consider some of the constraints separately, but they remain computationally complex, scale poorly with network size, and mainly converge only to local stationary points of relaxed or penalized versions of the problem. Recent \ac{DNN}-based solvers  can be used, but they suffer from  critical limitations: 
\begin{enumerate*}[label=(\emph{\roman*})]
\item \emph{training data scarcity}: given the absence of an optimal solver considering all the constraints, it is challenging to obtain data to train one neural network to solve the optimization problems with all the constraints jointly; 
\item \emph{lack of adaptability}: changes in network size ($K$,$L$), power budget, \ac{QoS} targets, fronthaul limits, or \ac{EE} requirements require retraining or manual redesign of the neural network architecture;
\item \emph{lack of interpretability}: neural predictors provide no explanation of why a particular allocation is chosen or whether it satisfies other system constraints.  
\end{enumerate*}

We therefore do not claim to solve \eqref{opt_UL}-\eqref{eq:ul_EE} and \eqref{opt_DL}-\eqref{eq:dl_EE}. Instead, we formulate these problems to precisely define the constraint set and the violation structure that the proposed framework targets, and we propose a two-stage  pipeline that reduces constraint violations without optimality or feasibility guarantees. The problems \eqref{opt_UL}-\eqref{opt_DL} thus serve as a specification of the desired system behavior rather than as a problem to be solved.

Specifically, the proposed framework operates as follows. The \ac{TT} predictor solves only the power-constrained subproblem obtained by removing constraints from the problem in \eqref{opt_UL}-\eqref{eq:ul_EE} (and analogously for \ac{DL}), for which a closed-form optimal solution exists \cite{miretti2022closed} but remains computationally complex. The \ac{SLM} controller then applies a heuristic correction to the \ac{TT} output to reduce violations of the remaining constraints. This correction has no feasibility guarantee: the corrected solution may still violate some constraints, particularly when the constraints are jointly infeasible given the limited network resources. The practical goal of the framework is to reduce the number and severity of constraint violations compared to the uncorrected \ac{TT} output while providing natural-language explanation, not to find a feasible or optimal solution to \eqref{opt_UL}-\eqref{opt_DL}.

\section{Tree-transformer(TT) architecture}\label{sec:tt_architecture}

In this section, we review the \ac{TT} model introduced in our preliminary work \cite{chafaa2025tree}. The \ac{TT} predicts \ac{UL} and \ac{DL} transmit powers directly from the spatial positions of \acp{AP} $\{\tilde{\mathbf{a}}_l\}_{l=1}^L$ and \acp{UE} $\{\tilde{\mathbf{u}}_k\}_{k=1}^K$, leveraging the strong correlation between geometry and large-scale channel statistics. By learning the mapping to the power allocation derived from the max-min \ac{SE} closed-form solution under power constraints only in \cite{miretti2022closed}, the \ac{TT} reduces computational complexity from $\mathcal{O}(K^3)$ to $\mathcal{O}(K)$ while achieving near-optimal performance \cite{chafaa2025tree}.
\begin{figure}[t]
  \centering
 \includegraphics[width=\columnwidth]{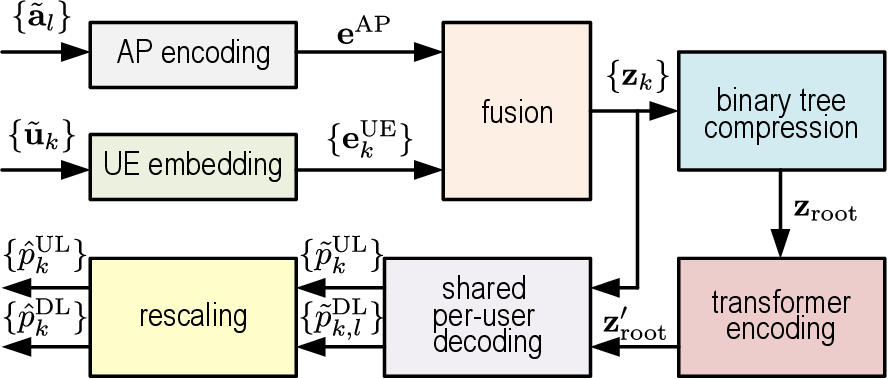}
  \caption{Diagram of the \acs{TT} architecture proposed in \cite{chafaa2025tree}.}
  \label{fig:model_architecture}
    \vspace*{-0.5cm}
  \end{figure}
The pipeline of the \ac{TT} architecture consists of the following key stages (illustrated in \figurename~\ref{fig:model_architecture}):
\begin{enumerate}[label=\emph{\alph*})]
    \item \emph{Spatial embeddings and fusion}: \ac{AP} coordinates are embedded via a two-layer \ac{MLP} as $\mathbf{e}_l^\mathrm{AP} = \mathrm{MLP}(\tilde{\mathbf{a}}_l) \in \mathbb{R}^{d_\mathrm{enc}}$ to compute a global network context $\mathbf{e}^\mathrm{AP} = \frac{1}{L} \sum_{l=1}^L \mathbf{e}_l^\mathrm{AP}$. Each \ac{UE} position is embedded as $\mathbf{e}_k^\mathrm{UE} = \mathbf{W}_\mathrm{UE} \tilde{\mathbf{u}}_k + \mathbf{b}_\mathrm{UE} \in \mathbb{R}^{d_\mathrm{enc}}$ and concatenated with the global \ac{AP} vector into fused descriptors $\mathbf{z}_k = [(\mathbf{e}_k^\mathrm{UE})^\Ttran, (\mathbf{e}^\mathrm{AP})^\Ttran]^\Ttran \in \mathbb{R}^{2d_\mathrm{enc}}$.

    \item \emph{Binary tree compression}: Fused descriptors $\{\mathbf{z}_k\}_{k=1}^K$ are projected into a common dimension $d_\mathrm{mod}$ and then hierarchically merged with a binary tree structure with  $M=\lceil\log_2 K\rceil$ stages using shared learnable weights, where $\lceil\cdot\rceil$ is the ceiling function. This reduces $K$ individual representations into a single global root descriptor $\mathbf{z}_\mathrm{root} \in \mathbb{R}^{d_\mathrm{mod}}$.

    \item \emph{Transformer encoding}: The root descriptor $\mathbf{z}_\mathrm{root}$ is refined through a $\nu_\mathsf{L}$-layer Transformer encoder with $\nu_\mathsf{H}$  self-attention heads, yielding an enriched context vector $\mathbf{z}_\mathrm{root}^\prime \in \mathbb{R}^{d_\mathrm{mod}}$ without incurring quadratic sequence-length complexity.

    \item \emph{Shared decoding and rescaling}: Each user descriptor $\mathbf{z}_k$ is concatenated with $\mathbf{z}_\mathrm{root}^\prime$ and fed into a shared two-layer \ac{MLP} decoder to predict normalized powers $\tilde{p}_k^{\mathrm{UL}}, \tilde{p}_{k,l}^{\mathrm{DL}} \in [0, 1]$. Final \ac{UL} powers are rescaled as $\hat{p}_k^{\mathrm{UL}} = (\overline{P}_{\mathrm{UL}} - \underline{P}_{\mathrm{UL}})\tilde{p}_k^{\mathrm{UL}} + \underline{P}_{\mathrm{UL}}$, while \ac{DL} powers are normalized per \ac{AP} budget as $\hat{p}_{k,l}^{\mathrm{DL}} = (\tilde{p}_{k,l}^{\mathrm{DL}} / \sum_{i=1}^{K}\tilde{p}_{i,l}^{\mathrm{DL}})\overline{P}_l^{\mathrm{DL}}$, yielding aggregate user allocations $\hat{p}_k^{\mathrm{DL}} = \sum_{l=1}^{L} \hat{p}_{k,l}^{\mathrm{DL}}$.
\end{enumerate}
For complete architectural implementation details and offline training protocols, please refer to \cite{chafaa2025tree}.

\section{Theoretical analysis of \acs{TT} predictions}\label{sec:analysis}

In this section, we provide a theoretical analysis for our \ac{TT} predictor, initially proposed in \cite{chafaa2025tree}. Specifically, we derive an upper bound on the power prediction error  and  the resulting optimality gap in the achievable  \ac{SE} by the \ac{TT} relative to the optimal solver in \cite{miretti2022closed}. The proofs are provided in the appendix with a more detailed version  available online \cite{Github_TT}. 

\subsection{Power prediction error bound}

Let the input be $X = (\{u_k\}_{k=1}^{K}, \{a_l\}_{l=1}^{L})$ containing \ac{UE} and \ac{AP} positions. We define the optimal power allocation mapping $f^\star(X) = [\mathbf{p}_{\mathrm{UL}}^\star, \mathbf{p}_{\mathrm{DL}}^\star] \in \mathbb{R}^{2K}$, where the powers are computed by the optimal max-min closed-form solution  \cite{miretti2022closed}. Let us also denote $\hat{\mathbf{p}}(X) = f_\theta(X)$  the mapping learned by the \ac{TT} during training relating the input to the output predicted powers.

To analyze the learning properties of the \ac{TT}, we characterize the regularity of the mapping $f^\star(\cdot)$ and the resulting \ac{SE}. In practical wireless systems, these quantities vary smoothly with the network geometry for several reasons. First, the large-scale fading coefficients depend smoothly on the distances between \acp{AP} and \acp{UE} through pathloss models, implying that small changes in \ac{UE}/\ac{AP} positions lead to small variations in the channel statistics. Second, the \ac{SINR} expressions are rational functions of the transmit powers and channel gains with denominators bounded away from zero due to the noise power, ensuring continuity and differentiability. Finally, the optimal power allocation is obtained from a continuous optimization problem whose objective and constraints depend smoothly on the channel statistics. Classical perturbation results therefore imply that the optimal solution varies continuously with the problem parameters \cite{bonnans2013perturbation}. These smoothness properties motivate the following assumptions.

\begin{assumption}[Lipschitz optimal mapping]\label{ass:Lipschitz_mapping}
There exists a constant $\lambda_f > 0$ such that for any two inputs $X_1, X_2$,
\begin{align}
\label{assump1}
\|f^\star(X_1)-f^\star(X_2)\|
\le
\lambda_f \|X_1-X_2\|.
\end{align}

The constant $\lambda_f$ is the Lipschitz constant \cite{bonnans2013perturbation} of the mapping $f^\star(\cdot)$ and quantifies the sensitivity of the optimal power allocation to variations in the network geometry. This assumption reflects the fact that small changes in \ac{UE}/\ac{AP} positions do not lead to arbitrarily large variations in the optimal power allocation.
\end{assumption}

We assume that \eqref{assump1}   holds on  compact subsets of $\mathcal{X}$ where the power-constrained max-min \ac{SE} problem  has a feasible solution and the channel statistics vary smoothly with \ac{UE}/\ac{AP} positions, which are satisfied conditions under standard path-loss models with $\sigma^2 > 0$. The assumption may fail at boundary conditions under high load where the \ac{SINR} approaches zero for some \acp{UE}. In such regimes, bounds in \theoremsname~\ref{th:1} and \ref{th:3} become looser with a larger effective $\lambda_f$ and requiring larger model capacity to achieve the same accuracy. \theoremname~\ref{th:2} is unaffected by $\lambda_f$. Notably, the  \ac{SE} results in \figurename~\ref{fig:se} show that the mapping remains learnable across all tested values of $K$, providing an empirical evidence for the practical validity of this assumption under different \ac{UE} loads.

\begin{assumption}[Lipschitz \acs{SE}]\label{ass:Lipschitz_SE}
The \ac{SE} is $\lambda_{\mathrm{SE}}$-Lipschitz with respect to the  power, i.e., for any two power vectors $\mathbf{p}, \mathbf{p'}$:
\begin{align}
|\mathrm{SE}_k(\mathbf{p}) - \mathrm{SE}_k(\mathbf{p'})|
\le
\lambda_{\mathrm{SE}} \|\mathbf{p} - \mathbf{p'}\|.
\end{align}

 This follows from the fact that $\mathrm{SE}_k(\mathbf{p})=\log_2\left(1+\mathrm{SINR}_k(\mathbf{p})\right)$ is differentiable with bounded gradients over compact power domains due to  
the bounded \ac{SINR} denominator. The constant $\lambda_{\mathrm{SE}}$ depends on the channel coefficients, noise power, and maximum transmit power, but remains finite in practical systems \cite{bonnans2013perturbation}.
\end{assumption}

The \ac{TT} predicts $\hat{\mathbf{p}}(X) = f_\theta(X)$, and the training minimizes the \ac{MSE} loss $\mathcal{L}=
\mathbb{E}_X \|f_\theta(X)-f^\star(X)\|^2$.
We denote the optimal model weights $\theta^\star
=
\arg\min_\theta
\mathbb{E}
\|f_\theta(X)-f^\star(X)\|^2$
and the empirical estimator obtained from a training dataset of size $S$ as
\begin{align}
\hat{\theta}
=
\arg\min_\theta
\frac{1}{S}
\sum_{i=1}^{S}
\|f_\theta(X_i)-f^\star(X_i)\|^2.
\end{align}

Following statistical learning theory \cite[\sectionname~5.2]{shalev2014understanding}, the prediction error can be decomposed into approximation error and estimation error. The approximation error reflects the limited representational capacity of the  \ac{DNN} architecture, while the estimation error arises from learning the \ac{DNN} weights using a finite training dataset:
\begin{align}
\label{error_decomp}
\mathbb{E}
\|f_{\hat{\theta}}(X)-f^\star(X)\|^2
\leq
\underbrace{\mathcal{E}_{\mathrm{approx}}}_{\textrm{model capacity}}
+
\underbrace{\mathcal{E}_{\mathrm{est}}}_{\textrm{finite data}}.
\end{align}

\begin{theorem}[Approximation error bound]\label{th:1}
Let $f^\star: \mathcal{X} \to \mathbb{R}^{2K}$ be the optimal power allocation mapping satisfying \assumptionname~\ref{ass:Lipschitz_mapping} with Lipschitz constant $\lambda_f$, defined on the compact normalized domain $\mathcal{X} \subseteq [0,1]^{d_{\mathrm{in}}}$ with $d_{\mathrm{in}} = 2(K+L)$. Let $f_\theta $ be a model with $\mathcal{P} \geq e$ parameters and \ac{ReLU} activations. Then, there exists a constant $C_{\mathrm{approx}} > 0$, depending  on $K$, $L$ and $\lambda_f$, such that
\begin{align}
\mathcal{E}_{\mathrm{approx}} 
\le 
C_{\mathrm{approx}}\left(\frac{\mathcal{P}}{\log \mathcal{P}}\right)^{-2/d_{\mathrm{in}}}.
\end{align}

\end{theorem}

\paragraph*{Interpretation}
From the \ac{DNN} universal approximation theorem  
\cite{hornik1989multilayer} and its refinement for \ac{ReLU} networks
\cite{yarotsky2017error}, it follows that continuous Lipschitz
functions on compact domains can be approximated with an
arbitrarily small error, provided sufficient \ac{DNN} capacity (size). \theoremname~\ref{th:1} establishes that the optimal power mapping $f^\star$ can be approximated by a \ac{DNN}, and that the approximation error decreases as the number of parameters grows. Moreover, \theoremname~\ref{th:1} represents a qualitative existence result, rather than a quantitative performance guarantee. \figurename~\ref{fig:se} provides quantitative empirical evidence of the \ac{TT}'s approximation quality, showing close agreement between the \ac{TT} output and the \ac{CFE} benchmark across all tested values of $K$.




\begin{theorem}[Estimation error bound]\label{th:2}
Given the Lipschitz \ac{MSE} loss function computed on normalized powers, the estimation error satisfies, with probability at least $1-\delta$ for any $\delta \in [0,1]$,
\begin{align}
\mathcal{E}_{\mathrm{est}}
&\le
\frac{2\sqrt{1+\frac{L}{K}}\left(\sqrt{2\log(2)\,D}+1\right) C_0 \cdot C_1^{\lceil \log_2 K \rceil}}{\sqrt{S}}\nonumber\\
&+\sqrt{\frac{8 \ln(2/\delta)}{S}},
\end{align}
where $D$ represents the depth of the model, $C_0$ and $C_1$ are constants independent of $S$ and $K$. 
\end{theorem}

\paragraph*{Interpretation}

First, the bound scales as $\mathcal{O}(1/\sqrt{S})$, which matches the standard statistical convergence rate for learning under bounded Lipschitz losses \cite{shalev2014understanding}.  This confirms that the \ac{TT} does not degrade the statistical efficiency compared to classical \acp{DNN}. Second, the dependence on the model depth $D$ appears  through the factor $\sqrt{D}$, indicating that increasing depth, which is necessary for expressivity, has a limited impact on generalization error.  However, the bound is not tight, but only provides the form of the dependence on $\mathcal{S}$, $D$ and $K$ for the proposed \ac{TT} architecture.

\subsection{\acs{SE} gap bound}\label{sec:se_gap}

Building on the derived bound for power prediction error, we provide an upper bound on the achievable \ac{SE} gap.

\begin{theorem}[\ac{SE} gap bound]\label{th:3}
Under \assumptionsname~\ref{ass:Lipschitz_mapping} and \ref{ass:Lipschitz_SE}, the expected gap between the per-\ac{UE} \ac{SE} achieved by the optimal power allocation $p^\star = f^\star(X)$ and the predicted power allocation $\hat{p} = f_{\hat{\theta}}(X)$ satisfies
\begin{align}
\mathbb{E}_X\left[\left|\mathrm{SE}_k(p^\star) - \mathrm{SE}_k(\hat{p})\right|\right]
\leq
\lambda_{\mathrm{SE}} \sqrt{\mathcal{E}_{\mathrm{approx}} + \mathcal{E}_{\mathrm{est}}},
\end{align}
with $\lambda_{\mathrm{SE}} \leq C_{sys} \sqrt{K}$, and $C_{sys}$ is a constant depending on system parameters as shown in the proof.  
\end{theorem}

\paragraph*{Interpretation}  
 \theoremname~\ref{th:3} links the power prediction error to the per-\ac{UE} \ac{SE} gap through the Lipschitz constant of the \ac{SE}. It supports the use of the \ac{MSE} as a training objective, since a smaller prediction error yields a smaller \ac{SE} gap bound.  The empirical agreement between the \ac{TT} and the closed-form solution in \figurename~\ref{fig:se} is an empirical evidence for the practical \ac{SE} performance of the \ac{TT}. Moreover, the constant $\lambda_{\mathrm{SE}}$ captures the \ac{SE} sensitivity  to power perturbations. It depends on system parameters, including channel gains, interference coefficients, noise power, and maximum transmit power. 


Overall, this analysis provides a theoretical foundation for the proposed \ac{TT} architecture with qualitative error bounds. The next section introduces the \ac{SLM} controller as a  constraint-aware correction layer on top of the TT to enforce additional system-level requirements not captured in the original \ac{TT} training objective.


\section{\acs{SLM} constraint-aware controller}\label{sec:controller}
While the \ac{TT} model is capable of learning the mapping from large-scale  statistics to near-optimal power allocation, it does not explicitly guarantee satisfaction of system-level constraints beyond the power budget. To address this limitation, we introduce an \ac{SLM} controller that operates as a corrective layer on top of the \ac{TT}-predicted powers to handle the potentially conflicting constraints in \eqref{opt_UL} and \eqref{opt_DL}. The full proposed framework is summarized in \algoname~\ref{alg:framework}.

\begin{algorithm}[t]
\caption{\acs{SLM}-based controller framework}
\label{alg:framework}
\begin{algorithmic}[1]

\Require \ac{TT} predictions, rate feedback, constraint profile
\For{each sample (i.e., \ac{UE}/\ac{AP} geometry)}
    \State Diagnose constraint violation
    \If{violations are detected}
        \State Build prompt from $\mathcal{S}$ and \ac{TT} prediction statistics
        \State Query \ac{SLM} correction policy
        \State Enforce per-field ranges and output validation
        \State Enforce \ac{AP}-\ac{UE}  connection safety
                \State Enforce hard power constraints
        
        \State Execute correction policy
    \Else
        \State Apply \ac{TT} predictions unchanged
    \EndIf
\EndFor

\end{algorithmic} 
\end{algorithm}

\subsection{Framework overview}
Using the spatial coordinates of \acp{UE} and \acp{AP} as input, the trained \ac{TT} predicts \ac{UL} and \ac{DL} power allocations that approximate the closed-form solution of the max-min \ac{SE} problem under power constraints only \cite{miretti2022closed}. Based on the achievable rate feedback, the system performs a structured diagnosis of all constraint violations. For each constraint, the diagnosis computes both a binary violation flag and a severity level (none / mild / severe). The diagnosis produces a compact structured summary $\mathcal{S}$ that characterizes the violation  without enumerating per-\ac{UE} power values, ensuring the representation is $\mathcal{O}(1)$ in token count regardless of $K$, for better scalability.


When violations are detected, the \ac{SLM} intervenes to propose a correction policy $\mathcal{\pi}$, including a set of scaling factors that are translated afterwards into per-\ac{UE} actions by a deterministic executor. The correction policy aims to adjust power levels and \ac{AP}-\ac{UE} associations from full connectivity to selected connections, in order to  satisfy as many constraints as possible through structured reasoning, without requiring retraining of the \ac{TT} model. Formally, the  \ac{SLM} produces the policy
\begin{align}
\pi 
= \mathrm{SLM}(\hat{\mathbf{p}}^{\mathrm{UL}}, \hat{\mathbf{p}}^{\mathrm{DL}}, \mathcal{S}),
\end{align}
where   $\mathcal{S}$ denotes the  network summary, comprising the network dimensions $(K,L)$, the constraint requirements, and the detected constraint violations. This design separates the \emph{ reasoning} task handled fully by the \ac{SLM} from the 
\emph{execution} task handled by a deterministic executor that translates the \ac{SLM}'s output correction factors into per-\ac{UE} values through deterministic arithmetic operations. The \ac{SLM} is well-suited for strategic reasoning in natural language over aggregate violation states; the deterministic executor is well-suited 
for exact per-\ac{UE} arithmetic using the full network state. Thus, the \ac{SLM} is not 
asked to enumerate per-\ac{UE} values (which would expose it to arithmetic hallucinations and token budget exhaustion), and the executor is 
not asked to reason about constraint tradeoffs (which would require hard-coded rules for all possible violation combinations).


Note that satisfying all constraints \eqref{eq:ul_QoS}-\eqref{eq:ul_EE} [\eqref{eq:dl_QoS}-\eqref{eq:dl_EE} in the \ac{DL}] is not always feasible due to their conflicting nature and the limited resources of the \ac{CFmMIMO} network. Therefore, a priority order is defined in the prompt of the \ac{SLM} to reason over the varying conflicts adaptively and provide a tradeoff to reduce constraint violations. In particular, \textcolor{blue}{the} \ac{AP}-\ac{UE} association is refined to alleviate overloaded \acp{AP} and reduce fronthaul usage through: 
\begin{enumerate*}[label=(\emph{\roman*})]
\item targeted \ac{AP} pruning by removing weak or non-critical \ac{AP}-\ac{UE} links, 
\item load redistribution by shifting resources from congested \acp{AP} to underutilized ones, and 
\item adaptive sparsification by increasing pruning aggressiveness under high system load. 
\end{enumerate*}
This mechanism transforms dense, inefficient allocations into structured and scalable ones. Finally before executing the corrections, power clips are applied unconditionally after all  corrections to guarantee that the power budget constraints remain satisfied.  Additionally, the \ac{AP}-\ac{UE} association safety check ensures every \ac{UE} retains at least one connection to its strongest \ac{AP} in case the user-dropping factor provided by the \ac{SLM} is different than zero.

To sum up, the \ac{SLM} plays the  role of a smart adaptive controller that works on top of the power allocator to supervise its output and adjust it when necessary. Moreover, the \ac{SLM}  generates natural language explanation of its  decisions to explain the resource allocation,  which is useful for network debugging, operator reporting, and the creation of labeled datasets for other learning tasks.

\subsection{\acs{SLM} prompt (input) and output}
\begin{figure*}[t]
  \centering
 \includegraphics[width=\textwidth]{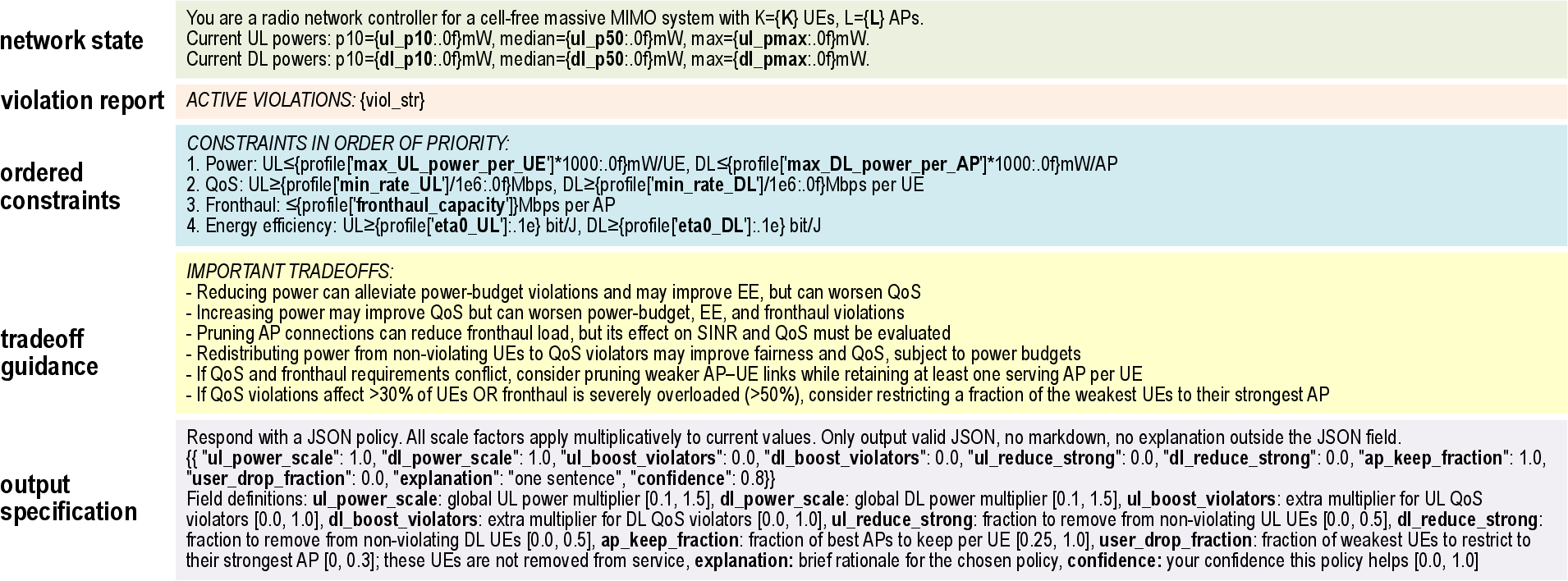}
  \caption{Full prompt template and structured output schema used by the \acs{SLM} controller.} 
  \label{fig:prmpt}
  \vspace*{-0.5cm}
  \end{figure*}

The \ac{SLM} is queried with a compact natural-language prompt constructed using the network summary $\mathcal{S}$. The prompt, illustrated in \figurename~\ref{fig:prmpt}, contains these components.
\begin{itemize}
    \item Network state: including network dimensions $(K,L)$ and a statistical description  of the current power allocation ($10^{\mathrm{th}}$ percentile, median and maximum for \ac{UL} and \ac{DL} powers) rather than all per-\ac{UE} values. This ensures the prompt length is limited and independent of $K$ (long sequences become unfeasible for \ac{SLM} with large $K$), which is critical for scalability to large networks, while retaining sufficient information.
    \item Violation report: A concise description of constraint violations and their severity and magnitude, for example: \ac{DL} \ac{QoS}: $8/20$ \acp{UE} below $40\Mbps$ (average gap $3.0\Mbps$, severity `mild'). The constraint requirements are also provided so that the \ac{SLM} has the numerical context needed to reason about corrections.
    \item Tradeoff guidance and output specification: The prompt  describes the key tradeoffs between constraints and instructs the \ac{SLM} to reason over these tradeoffs according to a priority order: power budget, \ac{QoS}, fronthaul, then \ac{EE}, which can be changed depending on the application.   
\end{itemize}

The \ac{SLM} is instructed to respond only with a structured \ac{JSON} policy containing a sequence of correction factors:
\begin{itemize}
    \item \ac{UL}/\ac{DL} power scaling factors ($[0.1,1.5]$),
    \item \ac{UL}/\ac{DL} power boost factors ($[0,1]$) applied to \ac{QoS}-violating \acp{UE},
    \item \ac{UL}/\ac{DL} power reduction factors ($[0,0.5]$) applied to non-violating \acp{UE} to free power for redistribution,
    \item Fraction of best \acp{AP} to keep per \ac{UE} ($[0.25,1]$),
    \item Fraction of weakest \acp{UE} to drop progressively under severe overload ($[0,0.3]$). A dropped \ac{UE} means it remains served only by its strongest \ac{AP}. It does not mean that a \ac{UE} is completely disconnected from the network.
\end{itemize}
The output also includes an explanation field and an optional confidence score in $[0,1]$. The explanation is a natural-language summary of the correction actions taken; its length and granularity are controlled by the output token budget allocated to the explanation field. The confidence score is a self-assessed indicator of how confident the \ac{SLM} is that the proposed corrections would reduce constraint violations. It is an optional parameter that can be  used to trigger a fallback policy, such as reverting to the unmodified \ac{TT} output or applying a deterministic rule-based controller, when the score falls below a user-defined threshold. In our simulations, the confidence score was not used to trigger a fallback policy. Calibration of the confidence score against actual correction outcomes is a possible direction  for future work.


The \ac{JSON} format of the output provides a structured, machine-readable representation of the corrective policy parameters generated by the \ac{SLM}. This allows the framework to apply the suggested actions without ambiguity or additional text processing, and improves robustness by preventing irrelevant natural-language responses (due to possible \ac{SLM} hallucinations) that could break the automated correction pipeline. 

\subsection{Advantages of the \acs{SLM}}



The practical value of the proposed framework lies  in its ability to \emph{reduce} constraint violations 
compared to a power-only predictor, in an adaptive, 
scalable, and interpretable manner, without retraining 
the \ac{TT} model when constraint requirements change. 
We demonstrate this empirically through the violation 
reduction metrics reported in \sectionname~\ref{sec:results} and the 
comparison with a deterministic rule-based controller.

Beyond handling conflicting constraints, the \ac{SLM} introduces additional system-level advantages. It can implicitly infer sparse \ac{AP}-\ac{UE} structures starting from full connectivity, effectively transforming a dense association into a more efficient topology adapted to the current network load. It also generalizes across different system sizes ($K,L$) and constraint profiles, since changes in these parameters only require an automatic update to the prompt rather than redesigning the controller. Finally, the \ac{SLM} produces human-readable explanations that describe the reasoning behind correction decisions, enabling interpretability of the resource allocation process and providing insights that are not accessible in purely rule-based or end-to-end neural network approaches.

 \subsection{Robustness measures for the \acs{SLM} output}
To improve robustness to language model hallucinations and formatting anomalies, the controller incorporates an output validation mechanism. First, the \ac{SLM} query and response extraction are executed within an exception-handled pipeline; any syntax, parsing, or token exhaustion error triggers a context-aware fallback policy selected from a pre-defined library tailored to the active violation profile (e.g., targeted \ac{AP} link pruning for fronthaul overloads or power rebalancing for \ac{QoS} degradation). Second, all parsed numeric fields undergo  range validation as defined in the prompt. Finally, unconditional hard constraints, specifically per-\ac{UE} \ac{UL} power caps, per-\ac{AP} \ac{DL} power budgets, and a minimum single-connection association check, are enforced after all policy operations. This  validation pipeline ensures that operational constraints are strictly satisfied regardless of formatting errors or irrational \ac{SLM} outputs. Our numerical results report  a $5.8\%$ fallback rate over all test samples (for Llama-3.1-8B-Instruct under the tight profile) showing that JSON parse failures occur occasionally as expected, but the fallback mechanism handles these cases.

\section{Numerical results}\label{sec:results}
In this section, we present numerical results to assess the performance of our approach for the CFmMIMO  system described in \sectionname~\ref{sec:system}. The main simulation parameters are reported in \tablename~\ref{tab:sim_params}.  All numerical results are averaged over $K$ \acp{UE} and $800$ test samples for each value of $K$. The constraint profiles in \tablename~\ref{tab:profiles} are designed to emulate two representative operating regimes. The nominal profile corresponds to standard operation with moderate throughput, fairness, and \ac{EE} requirements, as in conventional \ac{eMBB} \cite{3gpp38913}, whereas the tight profile models more demanding scenarios such as ultra-dense deployments (e.g., a crowded stadium), cell-edge service guarantees, or energy-constrained  operation \cite{giuliano20245g}. The constraint profile, in our numerical results, is set to ``tight''  unless stated otherwise.

\begin{table}[t]
\centering
\caption{\Ac{CFmMIMO} network parameters.}
\label{tab:sim_params}
\begin{tabular}{ll}
\hline
\textbf{Parameter} & \textbf{Value} \\
\hline
Network area & $500\meter \times 500\meter$ \\
Number of \acp{AP} $L$ & $16$ (uniformly deployed) \\
Antennas per \acs{AP} $N$ & $4$ \\
Fronthaul capacity ($C_l^{\mathrm{FH}}$) & $1\Gbps$\\
Carrier frequency & $2\GHz$ \\
Path-loss exponent & $3.67$ \\
\acs{UE}-\acs{AP} height difference & $10\meter$ \\
Shadow fading $F_{kl}$ & $\mathcal{N}(0, \zeta^2), \; \zeta^2 = 4\dB$ \\
Noise power $\sigma^2$ & $-94\dBm$ \\
Noise figure $\eta$ & $7\dB$ \\
Bandwidth $B$ & $20\MHz$ \\
Max. \acs{UL} transmit power $\overline{P}^\mathrm{UL}$ &   $100\mW$ \\
Max. \acs{DL} transmit power per \acs{AP} $\overline{P}_l^\mathrm{DL}$ &  $200\mW$ \\
\acs{UL} / \acs{DL} circuit power $\mu^{\mathrm{UL}}$ /$\mu^{\mathrm{DL}}$ & $2\Watt$ / $5\Watt$\\
Coherence block length $\tau_c$ & $200$ \\
Pilot length $\tau_p$ & $10$ \\
Pilot power $\rho$ & $100\mW$ \\
\acs{UL} / \acs{DL} data symbols $\tau_u$ / $\tau_d$ & $90$ / $100$ \\
\hline
\end{tabular}
\end{table}

\begin{table}[t]
\centering
\caption{Parameters for constraint profiles.}
\label{tab:profiles}
\begin{tabular}{lccc}
\hline
\textbf{Parameter}  & \textbf{Nominal} & \textbf{Tight} \\
\hline
$\gamma_k^{\mathrm{UL}}$ (Mbps)  & $20$ & $40$ \\
$\gamma_k^{\mathrm{DL}}$ (Mbps)  & $40$ & $60$ \\
$\alpha$  & $1.5$ & $2.0$ \\
$\eta_0^{\mathrm{UL}}$ ($\times10^{8}$ bit/J)  & $1.6$ & $2.4$ \\$\eta_0^{\mathrm{DL}}$ ($\times10^{8}$ bit/J)  & $2.4$ & $3.6$ \\
\hline
\end{tabular} 
\vspace*{-0.5cm}
\end{table}

The  \ac{TT}  is implemented in PyTorch and configured with the parameters in \tablename~\ref{tab:model_params}. The dataset and codes for its training  with $58,320$ samples are available in \cite{Github_TT}. For the \ac{SLM}-based controller, the open-source \emph{Llama-3.1-8B-Instruct} model with $8$ billion parameters \cite{touvron2024llama3} is adopted due to its favorable balance between reasoning capability and computational efficiency. All results use a single query per sample, with greedy decoding implemented as temperature $=0$ in \texttt{ollama}, and an output budget of $180$ tokens for all results (exceptionally set to $350$ for the explanation study). The reported results use \texttt{Ollama}'s default sampling parameters apart from the temperature, default quantization, and no fixed seed.

\begin{table}[t]
\centering
\resizebox{\columnwidth}{!}{%
\begin{tabular}{|l|c|l|c|}
\hline
\multicolumn{2}{|c|}{\textbf{model parameters}} & \multicolumn{2}{c|}{\textbf{training parameters}} \\ \hline
\acs{AP}/\acs{UE} embedding dimension $d_\mathrm{enc}$ & $32$ & learning rate & $10^{-3}$ \\ \hline
model dimension $d_\mathrm{mod}$ & $64$ & batch size  & $128$ \\ \hline
number of attention heads $\nu_\mathsf{H}$ & $4$ & number of epochs & $100$ \\ \hline
number of transformer layers $\nu_\mathsf{L}$ & $2$ & optimizer & AdamW \cite{zhou2024towards} \\ \hline
\end{tabular}
}
\caption{Model parameters and training configuration.}
\label{tab:model_params}
\end{table}



\subsection{\acs{SE} performance}
\begin{figure}[t]
  \centering
 \includegraphics[width=\columnwidth]{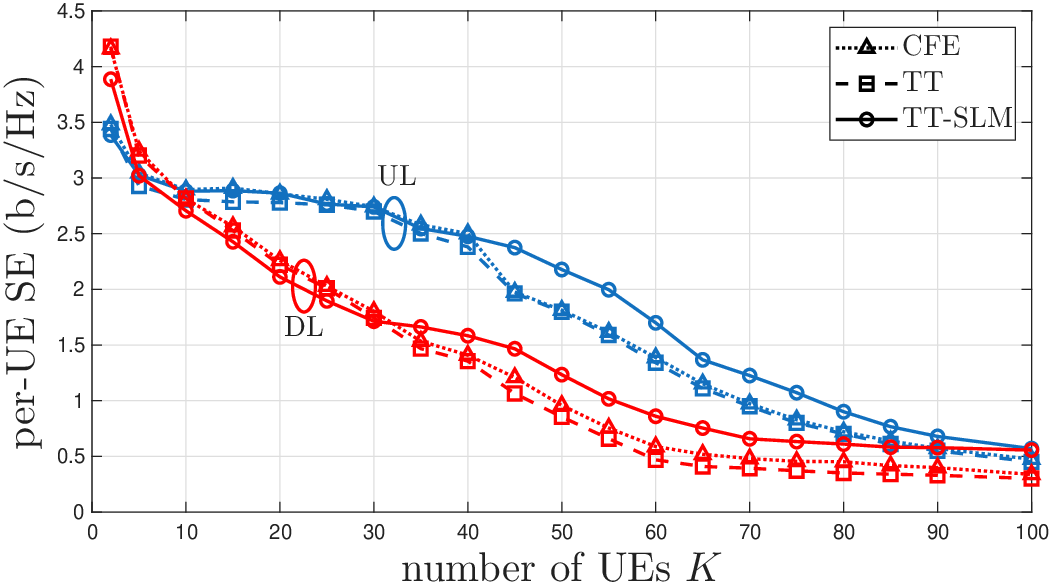}
  \caption{Average per-\acs{UE} \acs{SE} in \acs{UL} and \acs{DL} for increasing \acs{UE} load on the test set. The proposed \acs{TT}-\acs{SLM} framework adapts better under heavily loaded conditions.}
    \label{fig:se}
  \end{figure}

\figurename~\ref{fig:se} illustrates the average per-\ac{UE} \ac{SE} as a function of the number of \acp{UE} for both \ac{UL} and \ac{DL}. The  results are presented for the following  schemes:
\begin{itemize}
\item \emph{\ac{TT}-\ac{SLM}:}  \ac{AP}-\ac{UE} associations and power adjustments to \ac{TT} predictions are provided by the proposed \ac{SLM}-based controller using the prompt in \figurename~\ref{fig:prmpt}.
    \item \emph{\ac{TT}} \cite{chafaa2025tree}: A fully connected baseline where all \acp{AP} serve  \acp{UE}, with powers predicted  by the standalone \ac{TT}  under power constraints. Comparing \ac{TT} with \ac{TT}-\ac{SLM} allows us to isolate and quantify the explicit gain contributed by the \ac{SLM} reasoning on top of the \ac{TT} model.
   \item \emph{\acs{CFE}:} Also fully connected baseline, but the powers are computed using the \ac{CFE} \cite{miretti2022closed} for max-min \ac{SE} under power constraints only.
   
    
\end{itemize}

First, it can be observed that the trained \ac{TT} closely follows the \ac{CFE} benchmark, indicating good generalization capability on unseen test samples. This demonstrates that the \ac{TT} achieves \ac{SE} performance comparable to the closed-form solution of the max-min \ac{SE} optimization problem under power constraints, as discussed in \sectionname~\ref{sec:se_gap}, but with a significantly reduced computational complexity from $\mathcal{O}(K^3)$ to $\mathcal{O}(K)$. 

Second, when comparing the proposed \ac{TT}-\ac{SLM} framework with \ac{TT} and \ac{CFE}, it can be seen that under light \ac{UE} loads, the achieved \ac{SE} is similar or slightly lower. This behavior is expected since the \ac{SLM} controller performs multi-constraint tradeoff decisions rather than optimizing only the \ac{SE} objective, while full connectivity remains beneficial when the number of \acp{UE} is small and network resources are not heavily stressed. However, as the \ac{UE} load increases, the \ac{TT}-\ac{SLM} achieves higher \ac{SE} with a pooled average gain over all operating points of $34.2\%$, corresponding to average improvements of $16.8\%$ in the \ac{UL} and $59.7\%$ in the \ac{DL}. The improvement is due to the power adjustments that improve the rate of \ac{QoS}-violating \acp{UE} and adaptive \ac{AP}-\ac{UE} associations with reoptimized combining that improve the \ac{SINR} of the retained links. This results in using  the available network resources for the most beneficial \ac{AP}-\ac{UE} links, leading to improved \ac{SE} particularly under heavily loaded conditions.

\subsection{\acs{AP}-\acs{UE} connectivity and transmit power analysis}
\begin{figure}[t]
  \centering
 \includegraphics[width=\columnwidth]{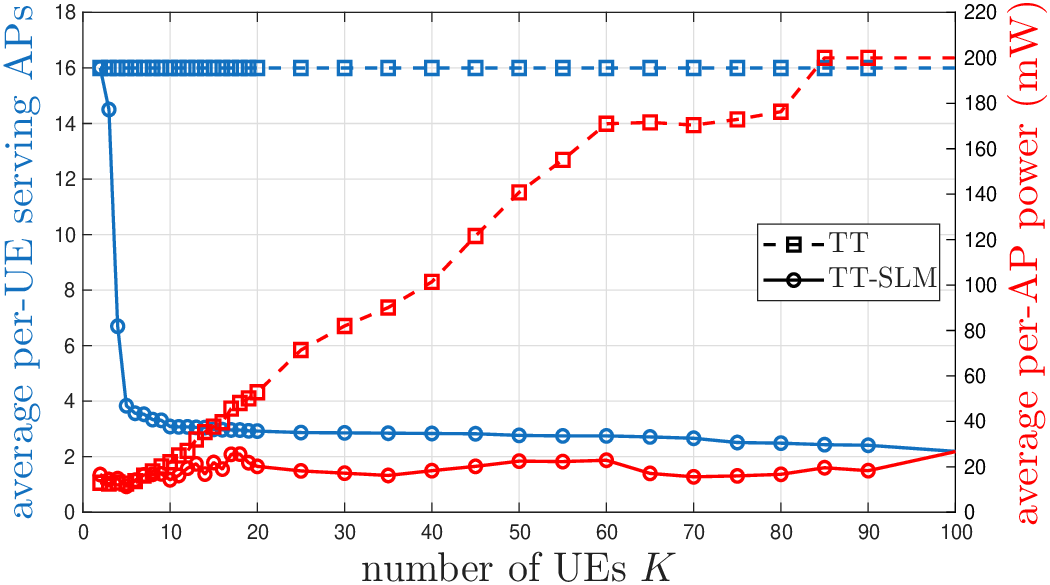}
  \caption{Average number of serving \acsp{AP} per \acs{UE} (left axis) and average per-\acs{AP} {\color{blue}transmit} power (right axis) as functions of the \ac{UE} load. The \acs{SLM} controller dynamically reduces unnecessary connections and optimizes power allocation, achieving  energy savings compared to the \acs{TT} baseline.}
  \label{assoc}
  \vspace*{-0.5cm}
  \end{figure}

In \figurename~\ref{assoc}, we evaluate both the average number of \acp{AP} serving each \ac{UE} and the average per-\ac{AP} consumed power in \ac{DL} across different user counts. As observed on the left axis, the \ac{TT} scheme maintains full connectivity, resulting in a constant average equal to the total number of \acp{AP}, since the \ac{TT} predicts only the power allocation without performing \ac{AP}-\ac{UE} association. In contrast, after applying the proposed \ac{SLM}-based controller, the average number of serving \acp{AP} per \ac{UE} decreases  as the network load increases. This behavior highlights the adaptive capability of the \ac{SLM} controller to dynamically adjust the \ac{AP}-\ac{UE} associations according to the current traffic conditions and constraint requirements.

Moreover, we report in Table \ref{tab:drop_fraction} the statistics of the average number of dropped \acp{UE} over all test samples for different \ac{UE} loads. The table shows that user dropping is negligible for small $K$ and increases progressively at high loads, illustrating again the adaptability of the \ac{SLM} corrections as opposed to a fixed rule-based policy that would have dropped a predefined fraction of \acp{UE} without any reasoning.

\begin{table}[t]

\centering
\caption{Average number of dropped \acp{UE}, tight profile, 
         Llama-3.1-8B-Instruct.}
\label{tab:drop_fraction}
\begin{tabular}{lccccccc}
\toprule
$K$ & 5 & 10 & 20 & 40 & 60 & 80 & 100 \\
\midrule
Average number & 0.0 & 0.0 & 0.0 & 3.7 & 8.1 & 11.2 & 18.3 \\
\bottomrule
\end{tabular}
\end{table}

The right axis of \figurename~\ref{assoc} illustrates the impact of these association strategies on the average per-\ac{AP} {\color{blue}transmit} power. While the baseline {\color{blue}transmit} power  climbs rapidly with the number of users, the \ac{SLM} controller  mitigates this growth, reducing the average per-\ac{AP} transmit power by $77\%$ across all tested \ac{UE} loads, with savings reaching $86\%$ under the highest load. This \textcolor{blue}{demonstrates} that, by selectively reducing unnecessary \ac{AP}-\ac{UE} connections, the \ac{SLM} controller achieves two practical benefits: minimizing interference, which reflects positively on \ac{SE} as seen in \figurename~\ref{fig:se}, and  reducing network {\color{blue}transmit} power consumption.

\subsection{Constraint violation analysis}

\begin{figure}[t]
  \centering
 \includegraphics[width=\columnwidth]{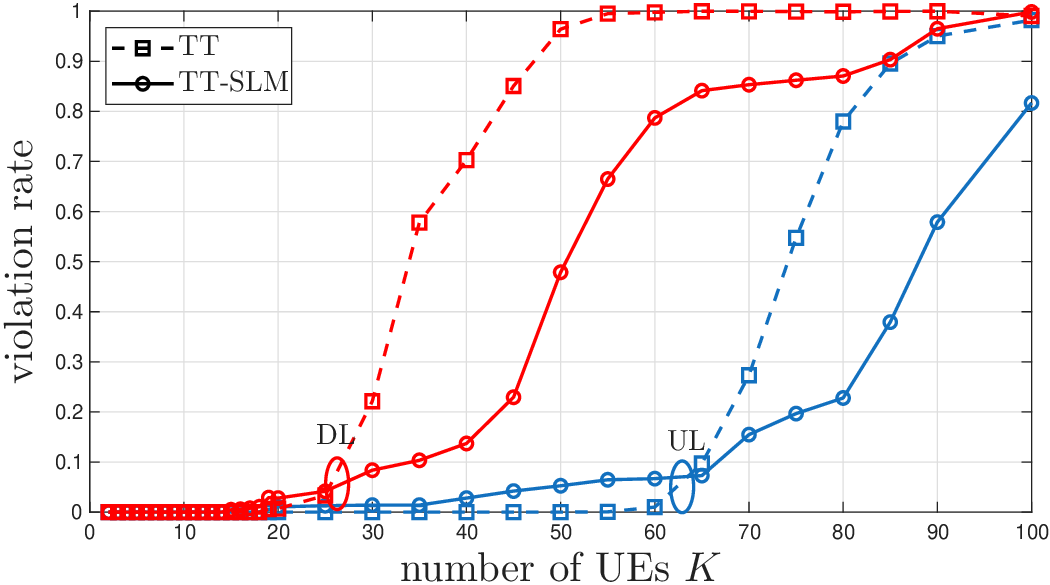}
  \caption{Fraction of \acsp{UE} violating their \acs{QoS} constraints for different user counts.}
  \label{QoS}
  \end{figure}

\begin{figure}[t]
  \centering
 \includegraphics[width=\columnwidth]{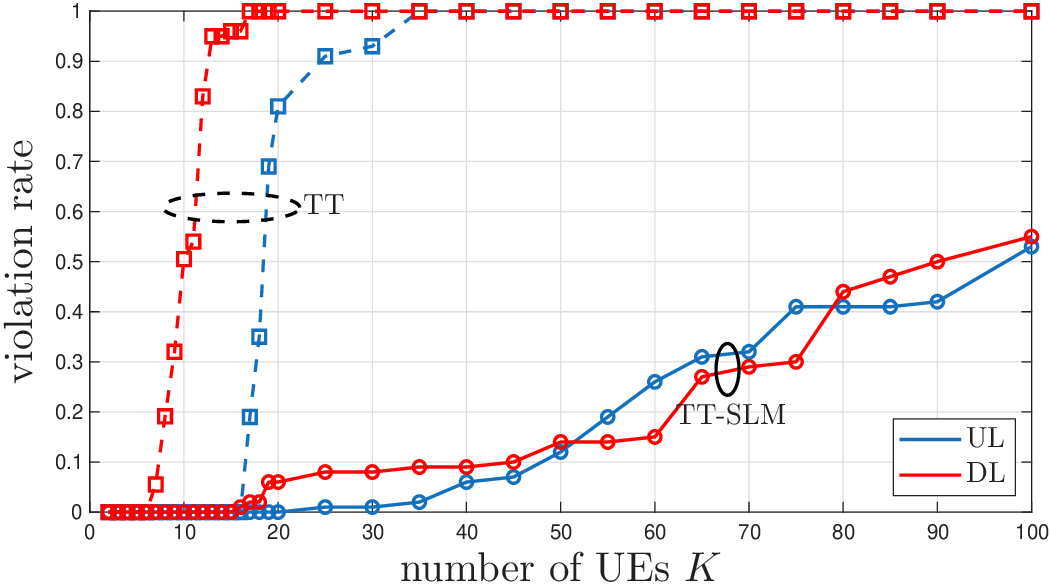}
  \caption{Fraction of test samples with fronthaul constraint violations for different user counts.}
  \label{FH}
  \vspace*{-0.5cm}
  \end{figure}

\begin{figure}[t]
  \centering
 \includegraphics[width=\columnwidth]{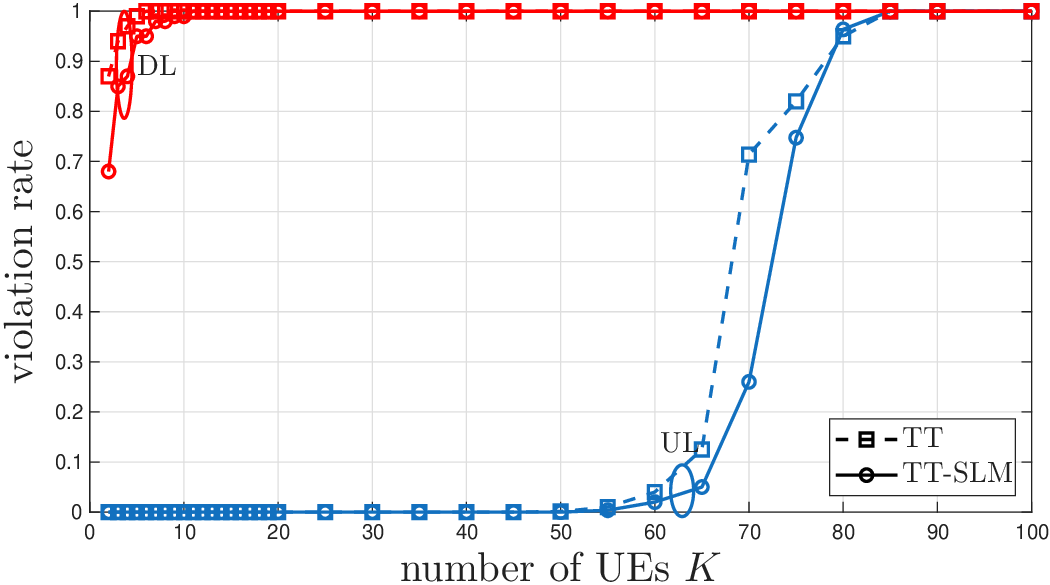}
  \caption{Fraction of test samples with \acs{EE} constraint violations for different user counts.}
  \label{EE}
  \end{figure}

\figuresname~\ref{QoS}-\ref{EE} evaluate the ability of the proposed framework to satisfy the \ac{QoS}, fronthaul, and \ac{EE} constraints across a range of network loads $K$, under the tight constraint profile. In each figure, results are shown for the standalone \ac{TT} predictor (before corrections) and the \ac{TT}-\ac{SLM} framework (after corrections) to isolate and illustrate the performance gains provided by the \ac{SLM} controller over heterogeneous constraints. The violation rate is defined as follows: for \ac{QoS}, it represents the fraction of \acp{UE} whose rate falls below the minimum threshold $\gamma_k$; for fronthaul capacity, it represents the fraction of test samples in which at least one \ac{AP} exceeds its fronthaul capacity $C_l^{\mathrm{FH}}$; for \ac{EE}, it represents the fraction of test samples in which the network-wide \ac{EE} falls below the threshold $\eta_0$. 


\textbf{\ac{QoS} violations (\figurename~\ref{QoS}).} The  \ac{TT}, trained only under power constraints, shows a sharp increase in \ac{QoS} violations as $K$ increases. \Ac{DL} violations begin emerging around $K=25$ and reach a violation rate of $1$ at approximately $K=50$, reflecting the  difficulty of simultaneously serving many \acp{UE} under a fixed  power budget and tight rate requirements. \Ac{UL} violations are more gradual, beginning around $K=60$ and reaching $1$ near $K=100$, consistent with the fact that \ac{UL} power is controlled per \ac{UE} rather than shared across a budget. The \ac{TT}-\ac{SLM} framework  reduces violations in both directions, demonstrating that the \ac{SLM}-based corrective policy, i.e., taking power from strong \acp{UE} and reallocating it proportionally to weaker ones, is effective in denser networks and extends the feasible operating range of the \ac{TT} predictor.

\textbf{Fronthaul violations (\figurename~\ref{FH}).} Fronthaul violations exhibit a steeper onset than \ac{QoS} violations, reflecting the aggregate nature of the fronthaul constraint: even a small number of active \acp{UE} can collectively overload an \ac{AP}'s fronthaul link when the network uses full connectivity. The standalone \ac{TT} shows \ac{DL} fronthaul violations reaching a rate of $1$ already at $K \approx 20$, and \ac{UL} violations saturating shortly thereafter. The \ac{TT}-\ac{SLM} framework achieves a significant and consistent reduction in  fronthaul violations across all $K$ values, reducing the violation rate from $1$ to below $0.1$ for $K \leq 45$ and maintaining lower violations throughout. This improvement is primarily attributed to the \ac{SLM} corrective policy of \ac{AP} pruning, which reduces the number of active \ac{AP}-\ac{UE} connections per overloaded \ac{AP}. The remaining violations at high $K$ reflect cases where satisfying the fronthaul  constraint without eliminating too many \ac{UE} connections becomes infeasible given the tight constraint profile and the  \ac{QoS} priority.

\textbf{Energy efficiency violations (\figurename~\ref{EE}).} For the \ac{DL} case, the standalone \ac{TT}  shows violations emerging at very small $K$ and rapidly saturating while the \ac{TT}-\ac{SLM}  slightly reduces  violations only for small loads. The \ac{SLM} controller refrains from applying corrections that would trade \ac{QoS} performance for marginal \ac{EE} gains, which represents an infeasible regime for this constraint under the tight profile. This provides empirical evidence of the adaptability of the \ac{SLM} controller when facing different constraints. In \ac{UL}, the standalone \ac{TT}  maintains near-zero \ac{EE} violations up to approximately $K=60$, after which violations increase rapidly and reach $1$ near $K=85$. The \ac{TT}-\ac{SLM} framework provides a moderate improvement. This confirms that the \ac{UL} \ac{EE} correction, by reducing power on inefficient non-\ac{QoS}-violating \acp{UE}, partially extends the feasible \ac{EE} operating range, although the improvement remains limited because the prioritized  \ac{QoS} constraints restrict aggressive power reduction at high $K$. Note that the adopted EE model serves as a conservative lower bound for the EE gains as it does not account for additional sources of power savings, such as \ac{AP} circuit and fronthaul power savings due to the refined \ac{AP}-\ac{UE} association after the \ac{SLM}'s corrections.

Overall, the three figures demonstrate that the \ac{TT}-\ac{SLM} framework consistently and meaningfully reduces constraint violations across the full range of $K$. The improvements are most pronounced at moderate network loads where violations exist but the system is not yet fully saturated, representing an operating regime of practical interest for adaptive resource management. At high loads approaching full saturation, some violations are irreducible due to the fundamental resource limitations of the system, which the \ac{SLM} correctly recognizes and reports through its natural-language explanation rather than applying counterproductive corrections.

\subsection{\acs{SLM} explanation and interpretability}

To illustrate the interpretability of the \ac{TT}-\ac{SLM} corrections, we provide an example of the output generated by the \ac{SLM} for a random test sample at $K=20$ \acp{UE}, reported in \tablename~\ref{tab:compact_params}, together with the full explanation.

\begin{table}[t]
\caption{\acs{SLM} correction policy for a sample with $K=20$.}
\label{tab:compact_params}
\centering
\begin{tabular}{lcclc}
\hline
\textbf{Action} & \textbf{\acs{UL}} & \textbf{\acs{DL}} & \textbf{Action} & \textbf{Value} \\
\hline
Power scaling factor           & $1.1$ & $1.0$ & \ac{AP} keep fraction   & $0.8$ \\
\ac{QoS} violators boost       & $0.4$ & $0.3$ & User drop fraction & $0.0$ \\
Strong-\ac{UE} power reduction & $0.2$ & $0.0$ & Confidence score   & $0.9$ \\
\hline
\end{tabular}
\vspace*{-0.3cm}
\end{table}

\begin{quote}
\small
\emph{``\ac{QoS} and fronthaul violations are simultaneously active. \ac{UL} power is increased globally by $10\%$ to improve \ac{UL} rates while \ac{DL} power is kept unchanged to avoid worsening the fronthaul load. \acp{UE} with \ac{QoS} violations receive an additional $40\%$ power boost in \ac{UL} and $30\%$ in \ac{DL} to recover their minimum rate. Power from non-violating \ac{UL} \acp{UE} is reduced by $20\%$. Each \ac{UE} retains connections to only its best $80\%$ of \acp{AP} to reduce fronthaul congestion.''}
\end{quote}

The proposed \ac{SLM} controller  produces a human-readable description of the detected violations, all corrective actions, or summarizes the dominant actions. We emphasize two design choices which are particularly important for interpretability and scalability. First, the \ac{SLM} output is structured as a compact set of correction factors rather than direct per-\ac{UE} power allocations. This design accounts for the limited context window and numerical reasoning capability of \acp{SLM}. Asking the model to generate corrected power values for all $K$ \acp{UE} would significantly increase the token budget and may introduce arithmetic hallucinations, where numerical outputs are confidently stated but inaccurate. In contrast, a compact policy representation remains concise, verifiable, and independent of $K$ for efficient scalability. Second, the content and length of the explanation text are controllable through the prompt and the allocated token budget. This configurability makes the explanation mechanism a practical tool 
that scales with the interpretability requirements 
of the deployment context.



\subsection{Impact of \acs{SLM} choice and constraint profile}
\tablename~\ref{tab:model_size} compares the violations correction performance of the \ac{TT}-\ac{SLM} framework across three different models (\emph{Llama-3.2-1B-Instruct}, \emph{Llama-3.1-8B-Instruct} and \emph{Llama-3.2-11B-Vision-Instruct}) and two constraint profiles computed over the $800$ test samples with $K=20$ \acp{UE}. The \ac{CR} represents the percentage of successfully corrected constraints among the total violations reported for a sample. The results are averaged over all test samples and include the $95\%$ \acp{CI} obtained by a paired bootstrap over the  test 
samples per trained $K$ value. We note that the models span two different Llama release families (3.1 and 3.2) and that the 11B model is used here in a text-only mode for fair comparison. Two main observations emerge.

\textbf{Effect of constraint profile.} Across all \ac{SLM} sizes, the correction rate under the nominal profile consistently exceeds that under the tight profile. This reflects the feasibility structure of the two profiles: under the tight profile, a larger fraction of violations arises from fundamental resource limitations such as insufficient power budget, limited fronthaul capacity, or incompatible \ac{EE} and \ac{QoS} requirements, leaving fewer violations in the correctable regime. Under the nominal profile, the looser constraints provide more flexibility for the \ac{SLM} corrective policy to reduce violations without introducing new ones. This confirms that the proposed framework adapts appropriately to the operating conditions, achieving high correction rates when feasible while also avoiding counterproductive corrections in infeasible regimes without requiring any redesign except an automatic update to the constraint parameters in the prompt. 

\textbf{Effect of model choice.} The results show that the  correction performance remains mainly stable across the three models despite their different families and parameter counts. Notably, the 1B model 
(\emph{Llama-3.2-1B-Instruct}) achieves correction 
rates close to those of the 8B model 
(\emph{Llama-3.1-8B-Instruct}) at one-third the 
inference time under both profiles. The 11B model 
(\emph{Llama-3.2-11B-Vision-Instruct}), despite 
having the largest parameter count, does not 
outperform the 8B model when queried with 
text-only prompts. This suggests that the policy 
inference task does not benefit from either large model capacity 
or multimodal pretraining once a minimum reasoning capability is reached. We caution that this comparison is not a controlled size ablation within a single 
model family, and results may differ with other 
model families or quantization configurations.


   \textbf{Inference time analysis.} The \ac{SLM} operates as an event-triggered corrective layer only when  violations are detected and targets power allocation based on large-scale fading rather than instantaneous channel variations. Channel measurements at $2~\text{GHz}$ in \cite[Table 1]{VieringSpatialLV} demonstrate that large-scale spatial statistics remain stable for $22.6~\text{s}$ at $3~\text{km/h}$ in urban environments, $9.7~\text{s}$ at $6~\text{km/h}$ in rural environments, $4.8~\text{s}$ at $1.5~\text{km/h}$ in indoor environments, and up to $0.5~\text{s}$ in high-speed vehicular scenarios ($120~\text{km/h}$) \cite[Section 6.3]{VieringSpatialLV}. These  bounds confirm that for low-to-moderate mobility scenarios, our  \ac{SLM} controller inference time falls well within the spatial stability time (except the 11B model), ensuring that the inferred correction policy remains  valid throughout the control cycle. For high-mobility scenarios where large-scale fading evolves on sub-second timescales, the \ac{SLM} correction layer in its current form is not applicable. Moreover, the reported \ac{SLM} inference times are obtained on a desktop \ac{GPU}. In practice, advanced server \acp{GPU}, quantization, and parallelized pipelines further reduce inference latency.



\begin{table}[t]

\centering
\caption{Impact of \acs{SLM} choice and constraint profile on correction performance at $K=20$.}
\label{tab:model_size}
\begin{tabular}{lccccc}
\toprule
\multirow{2}{*}{Profile} & \multirow{2}{*}{Model} & Conf.& \multirow{2}{*}{CR ($\%$)} & \multirow{2}{*}{\textbf{95\% CI}}  & \multirow{2}{*}{Time (s)} \\
& & score & & & \\
\midrule
\multirow{4}{*}{Tight}
  & 3.2-1B  & $0.802$ & $58.2$ & [57.18, 59.03] & $1.16$\\
  & 3.1-8B  & $0.900$ & $58.6$ & [57.81, 59.38] & $3.83$ \\
  & 3.2-11B & $0.844$ & $57.7$ &  [56.65, 58.65]& $7.37$ \\
\midrule
\multirow{4}{*}{Nominal}
  & 3.2-1B  & $0.801$ &  $81.1$ & [77.64, 84.15]& $1.18$ \\
  & 3.1-8B  & $0.900$ & $80.8$ & [76.80, 84.17] &  $3.80$ \\
  & 3.2-11B & $0.881$ & $74.8$ & [71.29, 77.86] & $7.31$ \\
\bottomrule
\end{tabular}
\vspace*{-0.3cm}
\end{table}

 \subsection{Comparison with a deterministic rule-based controller}
To isolate the contribution of the \ac{SLM}'s reasoning capability 
from the corrective actions themselves, we compare the TT-\ac{SLM} 
framework against a deterministic \ac{RB} controller 
that applies the same corrective operations, but with fixed predefined parameters following the same priority order. These parameters are tuned manually to give the best average performance across profiles, providing a fair  deterministic rule-based baseline. Results in \tablename~\ref{tab:rb_vs_slm} demonstrate that the \ac{SLM}'s adaptive parameter selection outperforms a 
deterministic rule-based controller applying the same 
corrective operations, confirming that the performance gains 
originate from the \ac{SLM}'s contextual reasoning over the joint 
violation state rather than from the operations themselves.
\begin{table}[t]

\centering
\caption{Correction rate comparison between \acs{RB} and \ac{SLM}-based controllers at $K=20$.}
\label{tab:rb_vs_slm}
\begin{tabular}{llccc}
\toprule
Profile & Controller & CR (\%)  \\
\midrule
\multirow{3}{*}{Nominal}
  & RB          & $68.3$          \\
  & \acs{TT}-\acs{SLM} (3.2-1B) & $81.1$           \\
  & \acs{TT}-\acs{SLM} (3.1-8B) & $80.8$ \\
\midrule
\multirow{3}{*}{Tight}
  & RB          & $47.2$          \\
  & \acs{TT}-\acs{SLM} (1B) & $58.2$           \\
  & \acs{TT}-\acs{SLM} (8B) & $58.6$  \\
\bottomrule
\end{tabular}
\end{table}

\section{Conclusion}\label{sec:conclusion}
This paper introduced a hybrid \ac{TT}-\ac{SLM} framework for scalable and interpretable power allocation in \ac{CFmMIMO} systems under multiple heterogeneous constraints. The proposed approach combines the low-complexity and network size-adaptive \ac{TT} architecture with an \ac{SLM}-based supervisory controller capable of reasoning over conflicting system constraints including \ac{QoS}, fronthaul capacity, and energy efficiency. Unlike conventional end-to-end neural approaches that require retraining when system requirements change, the proposed framework adapts to varying network conditions and constraint profiles through prompt-based corrective policies.

Theoretical analysis established  prediction error bounds for the \ac{TT} architecture and linked power prediction errors to \ac{SE} degradation, motivating the learning-based approach. Numerical results demonstrated that the standalone \ac{TT} achieves near-optimal \ac{SE} with significantly reduced complexity compared to closed-form solution. Moreover, the proposed \ac{TT}-\ac{SLM} framework reduces constraint violations across different operating regimes while dynamically learning sparse \ac{AP}-\ac{UE} associations that  improve \ac{SE} and reduce transmit power  for high network loads. Generated natural-language explanations provide interpretability for the power allocation decisions.
Finally, the proposed framework illustrated the potential of combining deep learning with language models reasoning for adaptive, autonomous, and explainable resource management. Future work may investigate   distributed learning \cite{chen2021distributed} and  mobility management \cite{zheng2024mobile} to handle high-mobility scenarios.
\section{Appendix}
\subsection{Proof of \theoremname~\ref{th:1}}
By \assumptionname~\ref{ass:Lipschitz_mapping}, $f^\star$ is $\lambda_f$-Lipschitz on the compact
normalized domain $\mathcal{X}\subseteq[0,1]^{d_{\mathrm{in}}}$,
so it belongs to the H\"{o}lder class
$\mathcal{C}^{0,1}([0,1]^{d_{\mathrm{in}}})$. By \cite[\theoremname~1]{yarotsky2017error}, for any
$\varepsilon\in(0,1)$, there exists a ReLU network $f_\theta$
with  $\mathcal{P}$ parameters satisfying
$\sup_{x\in\mathcal{X}}|f_{\theta,k}(x)-f_k^\star(x)|\le\varepsilon$
\begin{align}
\mathcal{P} \ge Q\,\varepsilon^{-d_{\mathrm{in}}}
\bigl(\ln(1/\varepsilon)+1\bigr),
\label{eq:yarotsky}
\end{align}
where $Q>0$ is a constant depending on $d_{\mathrm{in}}$ and $\lambda_f$.
 For $A\in(0,1)$ define
\begin{equation}
t_0=A\Bigl(\tfrac{\mathcal{P}}{\ln\mathcal{P}}\Bigr)^{1/d_{\mathrm{in}}},\qquad 
\varepsilon_0=1/t_0 ,
\end{equation}
and take $\mathcal{P}$ large such that $t_0>1$ and $\mathcal{P}\ge e$. Since 
$\ln\mathcal{P}\ge1$,
\begin{equation}
\ln t_0+1\le |\ln A|+\tfrac{1}{d_{\mathrm{in}}}\ln\mathcal{P}+1
\le C_1\ln\mathcal{P}, C_1=|\ln A|+\tfrac{1}{d_{\mathrm{in}}}+1 .
\end{equation}
Hence
\begin{equation}
Q\,t_0^{d_{\mathrm{in}}}(\ln t_0+1)\le Q\,A^{d_{\mathrm{in}}}\frac{\mathcal{P}}{\ln\mathcal{P}}\,C_1\ln\mathcal{P}
= Q\,C_1\,A^{d_{\mathrm{in}}}\,\mathcal{P}.
\end{equation}
Because $A^{d_{\mathrm{in}}}(|\ln A|+\tfrac1{d_{\mathrm{in}}}+1)\to0$ as $A\to0$, we can 
choose $A$ such that $Q\,C_1\,A^{d_{\mathrm{in}}}\le1$. Then 
$Q\,\varepsilon_0^{-d_{\mathrm{in}}}(\ln(1/\varepsilon_0)+1)\le\mathcal{P}$, so the 
sufficient condition~\eqref{eq:yarotsky} holds for $\varepsilon_0$, and a 
network with at most $\mathcal{P}$ weights achieves
\begin{equation}
\sup_{x\in\mathcal{X}}|f_{\theta,k}(x)-f^\star_k(x)|\le\varepsilon_0
=Q_3\Bigl(\tfrac{\mathcal{P}}{\ln\mathcal{P}}\Bigr)^{-1/d_{\mathrm{in}}},\qquad Q_3=1/A .
\end{equation}

\textit{Extension to vector outputs and MSE.}
Since each component $f_i^\star$ is $\lambda_f$-Lipschitz, the bound
applies componentwise with the same $Q_3$, giving
$\sup_x\|f_\theta(x)-f^\star(x)\|_\infty
\le Q_3(\mathcal{P}/\ln\mathcal{P})^{-1/d_{\mathrm{in}}}$ \cite[Remark~1]{yarotsky2017error}.
Using $\|v\|^2\le 2K\|v\|_\infty^2$ and taking
the expectation over $X$ yields
\begin{align}
\mathcal{E}_{\mathrm{approx}}
\le
\underbrace{2K Q_3^2}_{C_{\mathrm{approx}}}
\!\left(\frac{\mathcal{P}}{\ln\mathcal{P}}\right)^{-2/d_{\mathrm{in}}}.
\end{align}
\subsection{Proof of \theoremname~\ref{th:2}}

\textit{Step 1: Rademacher complexity bound.}
The estimation error  is controlled by the Rademacher complexity $\mathcal{R}$ \cite{shalev2014understanding,bartlett2002rademacher}, which measures how well a model class can fit random noise. Large $\mathcal{R}$ means that the model is highly complex and can fit noise well leading to a higher risk of overfitting  while small $\mathcal{R}$ implies that the model's complexity is controlled, leading to less overfitting and better generalization. Let $\mathcal{F} = \{f_\theta\}$ be the model class induced by the \ac{TT} architecture, $\mathcal{L}(\cdot,\cdot)$  denotes a Lipschitz loss function in its first argument and bounded in $[0,1]$, and let $ \mathcal{L} \circ \mathcal{F}$ denote the loss-composed function class. Then, for any $\delta \in [0,1]$, with probability at least $1-\delta$ \cite[\theoremname~8]{bartlett2002rademacher}:
    \begin{align}
    \mathcal{E}_{\mathrm{est}}
    \le
    \mathcal{R}(\mathcal{L} \circ \mathcal{F})
    +
    \sqrt{\frac{8 \ln(2/\delta)}{S}},
    \end{align}
where $\mathcal{R}(\mathcal{L} \circ \mathcal{F})$ denotes the  Rademacher complexity of the loss-composed function class. 

\textit{Step 2: Contraction and Lipschitz constant.}
By the contraction inequality \cite[Lemma~5.7]{mohri2018foundations},
$\mathcal{R}(\mathcal{L}\circ\mathcal{F})
\le \lambda_{\mathcal{L}}\mathcal{R}(\mathcal{F})$ and a direct computation of the \ac{MSE} Lipschitz constant
$\lambda_{\mathcal{L}} = \vert\vert \nabla_a\ell(a,b)\vert\vert = \sqrt{2/K}$, we get
  \begin{align}
    \label{contraction}
    \mathcal{E}_{\mathrm{est}}
    \le
    \frac{\sqrt{2}}{\sqrt{K}} \mathcal{R}(\mathcal{F})
    +
    \sqrt{\frac{8 \ln(2/\delta)}{S}}.
    \end{align}

\textit{Step 3: Norm-based bound on $\mathcal{R}(\mathcal{F})$.}
By \cite[\theoremname~1, Remark~1]{golowich2020size},
applied to the $D$-layer  \ac{TT} with
input bound $B_X=\sqrt{2(K+L)}$ and $\mathbf{W}_j$ denotes a layer's weight matrix,
\begin{align}
\mathcal{R}(\mathcal{F})
\le
\frac{B_X\bigl(\sqrt{2\log(2)D}+1\bigr)
      \prod_{j=1}^{D}\|\mathbf{W}_j\|_F}{\sqrt{S}}.
\end{align}

\textit{Step 4: \ac{TT} architecture decomposition.}
The depth satisfies $D=D_0+\lceil\log_2 K\rceil$,
where $D_0$ covers the non-tree part.
Weight sharing  across the
$\lceil\log_2 K\rceil$ tree levels yields
$\prod_{j=1}^{D}\|\mathbf{W}_j\|_F
=C_0\cdot\|\mathbf{W}_{\mathrm{tree}}\|_F^{\lceil\log_2 K\rceil}$ with $C_0 = \prod_{j \in \mathrm{non-Tree}} \|\mathbf{W}_j\|_F$. 
With $\|\mathbf{W}_{\mathrm{tree}}\|_F\le C_1$, we have
\begin{align}
\prod_{j=1}^{D}\|\mathbf{W}_j\|_F
\le C_0\cdot C_1^{\lceil\log_2 K\rceil}.
\label{eq:frob}
\end{align}

\textit{Step 5: Final bound.}
Substituting \eqref{eq:frob} and
$\lambda_{\mathcal{L}}\cdot B_X
=(\sqrt{2}/\sqrt{K})\cdot\sqrt{2(K+L)}
=2\sqrt{1+L/K}$
into the chain of inequalities from Steps 1-3 gives
\begin{align}
\mathcal{E}_{\mathrm{est}}
\le
\frac{2\sqrt{1+\frac{L}{K}}
      \bigl(\sqrt{2\log(2)D}+1\bigr)
      C_0\,C_1^{\lceil\log_2 K\rceil}}{\sqrt{S}}
+\sqrt{\frac{8\ln(2/\delta)}{S}}.
\end{align}

\subsection{Proof of \theoremname~\ref{th:3}}

\textit{Step 1: \ac{SE} gap via Lipschitz continuity.}
By \assumptionname~\ref{ass:Lipschitz_SE}, for each user $k$,
$|\mathrm{SE}_k(\hat{p})-\mathrm{SE}_k(p^\star)|
\le \lambda_{\mathrm{SE}}\|\hat{p}-p^\star\|_2$.
Taking the expectation over $X$ and applying
Jensen's inequality
$\mathbb{E}_X\!\left[\|f_{\hat{\theta}}(X) \!-\! f^\star(X)\|_2\right] \!\leq\! \sqrt{\mathbb{E}_X \|f_{\hat{\theta}}(X) \!-\! f^\star(X)\|_2^2}$ yields
\begin{align}
\mathbb{E}_X\!\bigl[|\mathrm{SE}_k(\hat{p})\!-\!\mathrm{SE}_k(p^\star\!)|\bigr]
\!\le\!
\lambda_{\mathrm{SE}}
\sqrt{\mathbb{E}_X\!\|f_{\hat{\theta}}(X)\!-\!f^\star(X)\|_2^2}
\end{align}
Using \eqref{error_decomp} yields 
\begin{align}
    \mathbb{E}_X\left[\left|\mathrm{SE}_k(p^\star) - \mathrm{SE}_k(\hat{p})\right|\right]
\leq
\lambda_{\mathrm{SE}} \sqrt{\mathcal{E}_{\mathrm{approx}} + \mathcal{E}_{\mathrm{est}}}.
\end{align}

\textit{Step 2: Bounding $\lambda_{\mathrm{SE}}$.}
For the \ac{UL} case, the \ac{SE} is
$\mathrm{SE}_k^{\mathrm{UL}}
=\frac{\tau_u}{\tau_c}\log_2(1+\mathrm{SINR}_k^{\mathrm{UL}})$,
where
$\mathrm{SINR}_k^{\mathrm{UL}}
=p_k^{\mathrm{UL}}A_{kk}/I_k$, $A_{kk} = |\mathbb{E}\{v_k^H h_k\}|^2$,
$I_k=\sum_{i\ne k}p_i^{\mathrm{UL}}A_{ki}+\sigma^2B_k\ge\sigma^2B_k>0$ with $B_k = \mathbb{E}\{\|v_k\|^2\}$.
By the mean value theorem \cite{rudin2021principles},
$\lambda_{\mathrm{SE}_k}^{\mathrm{UL}}
\le\sup_{p^{\mathrm{UL}}}\|\nabla_{p^{\mathrm{UL}}}
\mathrm{SE}_k^{\mathrm{UL}}\|_2$.
Computing the partial derivatives via the chain rule,
bounding $1+\mathrm{SINR}_k\ge1$,
$I_k\ge\sigma^2B_k$, and
$p_k^{\mathrm{UL}}\le\bar{P}^{\mathrm{UL}}$, gives
\begin{align}
\left|\frac{\partial\mathrm{SE}_k^{\mathrm{UL}}}
     {\partial p_k^{\mathrm{UL}}}\right|
&\le \frac{\tau_u}{\tau_c\ln2}\frac{A_{kk}}{\sigma^2B_k},\\
\left|\frac{\partial\mathrm{SE}_k^{\mathrm{UL}}}
     {\partial p_j^{\mathrm{UL}}}\right|
&\le \frac{\tau_u}{\tau_c\ln2}
     \frac{\bar{P}^{\mathrm{UL}}A_{kk}A_{kj}}{(\sigma^2B_k)^2},
     \quad j\ne k.
\end{align}
Applying the norm property $\|v\|_2\le\sqrt{K}\|v\|_\infty$ and defining
$G_k^{\mathrm{UL}}
=\max\!\left\{\frac{A_{kk}}{\sigma^2B_k},\,
\max_{i\ne k}\frac{\bar{P}^{\mathrm{UL}}A_{kk}A_{ki}}
{(\sigma^2B_k)^2}\right\}$,
we obtain
$\lambda_{\mathrm{SE}_k}^{\mathrm{UL}}
\le\frac{\tau_u\sqrt{K}}{\tau_c\ln2}G_k^{\mathrm{UL}}$. Taking the maximum over all users yields $\lambda_{\mathrm{SE}} \leq C_{sys} \sqrt{K}$, with $C_{sys}=\frac{\tau_u}{\tau_c \ln 2}\, \max_k G_k^{\mathrm{UL}}$ in the \ac{UL} case.

An analogous derivation for the \ac{DL} case yields $\lambda_{\mathrm{SE}}^{\mathrm{DL}} 
\le  \sqrt{K}
\frac{\tau_d}{\tau_c \ln 2}\, \max_k G_k^{\mathrm{DL}}$, where $G_k^{\mathrm{DL}}$ is defined similarly using the \ac{DL} \ac{SINR} expressions.

\bibliographystyle{IEEEtran}
\bibliography{IEEEabrv, biblio}

\end{document}